\documentclass{egpubl}
\usepackage{eurovis2027}

\CGFccby

\usepackage[T1]{fontenc}
\usepackage{dfadobe}  

\biberVersion
\BibtexOrBiblatex
\usepackage[backend=biber,bibstyle=EG,citestyle=alphabetic,backref=true, maxbibnames=99]{biblatex} 
\electronicVersion
\PrintedOrElectronic
\ifpdf \usepackage[pdftex]{graphicx} \pdfcompresslevel=9
\else \usepackage[dvips]{graphicx} \fi

\usepackage{egweblnk}

\title[Drawing on Graphs to Visualize Sets]%
      {Drawing on Graphs to Visualize Sets}

\author[S. van den Broek, W. Meulemans, B. Speckmann]
{\parbox{\textwidth}{\centering S. van den Broek\orcid{0009-0005-6677-3916}, W. Meulemans\orcid{0000-0002-4978-3400},
        and B. Speckmann\orcid{0000-0002-8514-7858} 
        }
        \\
{\parbox{\textwidth}{\centering TU Eindhoven, The Netherlands}
}
}

\newcommand{\mypar}[1]{\noindent\textbf{#1}}

\newcommand{\hypergraph}{\mathcal{H}}
\newcommand{\graph}{\mathcal{G}}
\newcommand{\support}{\mathcal{S}}

\usepackage{subcaption}
\usepackage{xspace}

\usepackage{stfloats}
\usepackage{booktabs}

\begin{document}

\newcommand{\stepone}{\hyperref[sec:represent]{Step~1}\xspace}
\newcommand{\steptwo}{\hyperref[sec:drawgraph]{Step~2}\xspace}
\newcommand{\stepthree}{\hyperref[sec:support]{Step~3}\xspace}
\newcommand{\stepfour}{\hyperref[sec:redrawgraph]{Step~4}\xspace}
\newcommand{\stepfive}{\hyperref[sec:render]{Step~5}\xspace}
\newcommand{\one}{\hyperref[sec:represent]{1}\xspace}
\newcommand{\two}{\hyperref[sec:drawgraph]{2}\xspace}
\newcommand{\three}{\hyperref[sec:support]{3}\xspace}
\newcommand{\four}{\hyperref[sec:redrawgraph]{4}\xspace}
\newcommand{\five}{\hyperref[sec:render]{5}\xspace}

\teaser{
\centering
\includegraphics[scale=1]{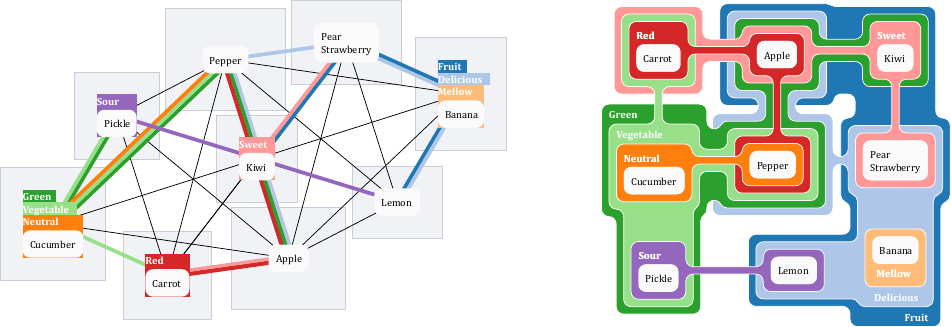}
\caption{GraphSets represents a set system (hypergraph $\hypergraph$) with its clique graph $\graph$, uses Kamada-Kawai to draw $\graph$ with rectangles (sized according to set memberships and labels) as vertices (left), computes a hypergraph support $\support$ for $\hypergraph$ on the drawing of $\graph$ (left, colored edges), redraws $\support$ orthogonally, and renders the sets using Kelp-style visuals for the final set visualization (right). Dataset from RectEuler~\cite{paetzold2023recteuler}. }
\label{fig:fruit}
}

\maketitle
\begin{abstract}
Visualizations of abstract set systems have to solve two interconnected problems: finding positions for the set elements and creating readable enclosing shapes or connecting geometries to represent the sets. 
In this paper we present \emph{\textbf{GraphSets}}: a simple and efficient pipeline that views an abstract set system as a hypergraph $\hypergraph$ and draws $\hypergraph$ using standard building blocks from the literature.
We first compute positions for the vertices of $\hypergraph$ using the clique graph $\graph$ of $\hypergraph$ and a Kamada-Kawai force-directed graph layout. Then we use a heuristic based on Euclidean minimum spanning trees to compute a short support $\support$ for $\hypergraph$. Kamada-Kawai places vertices so that their geometric distances match their graph-theoretic shortest-path distances; the support $\support$ inherits this information via the Euclidean distances between vertices. We use algorithms for orthogonal graph layout to draw $\support$ in a structured manner and render the sets in a visual style inspired by Kelp diagrams~\cite{dinkla2012kelpdiagrams}. GraphSets are compact and readable; they compete with and frequently out-perform complex and slow state-of-the-art approaches.


\end{abstract}  

\section{Introduction}

\begin{figure*}[t]
\centering
\includegraphics{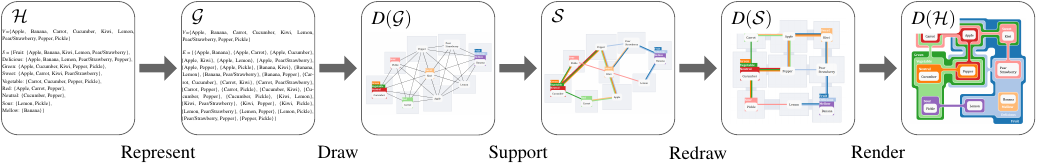}
\caption{The GraphSets pipeline: five steps, illustrated on the teaser dataset. }
\label{fig:pipeline}
\end{figure*}

Sets naturally arise in many application domains---from social sciences and life sciences, to machine learning and cybersecurity---as a way to model complex data and their interactions. Set visualization \cite{alsallakh2016state,fischer2021hypergraphvissurvey} is a primary tool to explore, analyze, communicate, and generally understand the phenomena that set systems model. To visualize an abstract set system one has to solve two interconnected problems: finding positions for the set elements and creating readable enclosing shapes or connecting geometries to represent the sets. 

Traditional approaches such as Venn and Euler diagrams use simple shapes, such as circles or ellipses, to represent sets. This leverages the Gestalt principle of grouping, but as set systems become more complex, good element positions and enclosing shapes become difficult to compute \cite{micallef2014eulerape}. State-of-the-art techniques such as MosaicSets~\cite{rottmann2022mosaicsets}, Blocksets~\cite{novakova2025blocksets}, and RectEuler~\cite{paetzold2023recteuler} hence use dedicated ILP formulations that tend to deliver results of high quality but do not scale. Even set systems of medium size (61 elements and 10 sets) force most of these methods to split sets, with detrimental effects on the readablity of the visualization.

In certain settings, the set elements might have prescribed coordinates such as geographic locations in maps or positions in a scatterplot. For such \emph{spatial set systems}, one needs only find a representation for the sets. The corresponding techniques are generally more efficient than those for abstract set systems~\cite{alper2011design,broek2024simplesets,castermans2019short,collins2009bubble,meulemans2013kelpfusion,wang2022f2bubbles,dinkla2012kelpdiagrams}.

A natural approach to visualizing abstract set systems is hence to forego the joined optimization of element positions and set representations, and to use a two-step pipeline instead: first find positions for the elements and then use one of the efficient techniques for spatial sets to  create the representations of the sets. Notable examples that follow this approach are ``Untangling Euler Diagrams"~\cite{riche2010untangling} and MetroSets~\cite{jacobsen2021metrosets}. ``Untangling Euler Diagrams'' represents sets only with nested rectangles. This design is too restrictive to represent all possible set systems. The paper alleviates this issue by either: splitting sets  (ComED) or representing elements multiple times (DupED), and connecting corresponding visual elements with their barycenter. However, both solutions quickly clutter the visualization once set systems grow beyond a certain size (see \cite[Figure 12]{riche2010untangling}). MetroSets is the closest to our proposed pipeline. However, it uses only path-supports in combination with a drawing style inspired by metro maps. The resulting visualizations are rather sparse and not space efficient (see \autoref{fig:magic:MetroSets}). Moreover, empirical evidence suggests that branching geometries may be preferable over a single path per set \cite{meulemans2013kelpfusion}.

\mypar{Definitions and notation.} Our proposed pipeline to visualize abstract sets uses building blocks from the graph drawing literature. In our exposition, we hence represent a set system as a \emph{hypergraph} $\hypergraph = (V, S)$ consisting of a set $V$ of \emph{vertices} (the elements in the set system) and a set $S \subseteq \mathcal{P}(V)$ of \emph{hyperedges} (the sets in the set system) over these vertices.
For a vertex $v$ and hyperedge $s$ with $v \in s$, we say that $v$ is \emph{contained} in $s$ and $s$ is \emph{incident} to $v$.  

There are various ways to draw hypergraphs.
Most commonly, the vertices of the hypergraph are drawn as points and the hyperedges either as enclosing shapes~\cite{bertault2000drawing} (subset-standard), spanning structures~\cite{makinen1990draw} (edge-standard), or faces in a subdivision~\cite{zykov1974hypergraphs, oliver2023hypergraph} (Zykov drawing).
In a subdivision drawing~\cite{DBLP:conf/gd/KaufmannKS08}, vertices of the hypergraph are faces in a subdivision and hyperedges are not drawn explicitly but the faces of their vertices are required to form a connected component.
There is also work~\cite{DBLP:conf/gd/GoethemKKMSW17} that represents vertices as squares and hyperedges as connected polygons that cover the squares of its vertices.

For GraphSets we use a so-called \emph{support}~\cite{johnson1987hypergraph,buchin2011planar} for a hypergraph $\hypergraph = (V,S)$: a regular graph~$\support$ which captures the connectivity of $\hypergraph$. Specifically, 
$\support = (V,E)$ is a graph with the same vertex set as $\hypergraph$ and the property that each hyperedge in $S$ induces a connected subgraph of~$\support$. We call a support \emph{labeled} if each edge is specifically labeled with one or more hyperedges, such that for each hyperedge the subset of edges labeled with that hyperedge is a connected subgraph of $\support$. Note that such a labeled support does not have to label all edges in the induced subgraph; the labeling is used only to represent which connections of the support are to be used when drawing each hyperedge. To create a compact visualization we need a compact support. Computing optimal supports that are short and avoid crossings is computationally hard in many settings \cite{multicolor,planarsupports,supportfirst,kmn-mtshled-14,dobler2026representing,castermans2019short}, and only efficiently solvable in restricted cases \cite{redbluetrees,brandes,planarsupports,coloredspanninggraphs,kmn-mtshled-14,treemin,dobler2026representing}. However, to balance length and crossings, there are good heuristics \cite{castermans2019short}, one of which we employ for GraphSets.

\mypar{Contributions and organization.} Our GraphSets pipeline has five steps (see \autoref{fig:pipeline}). The input is a set system in the form of a hypergraph $\hypergraph = (V, S)$. \stepone is a simple conversion: we represent $\hypergraph$ 
with its \emph{clique graph}~$\graph$. \steptwo creates a drawing of $\graph$ using the force-directed layout algorithm by Kamada and Kawai~\cite{kamada1989algorithm}. We represent each vertex $v$ by a rectangular box whose size is determined by the number of sets that contain $v$, as well as potential set labels. Kamada-Kawai attempts to place vertices such that their distances match their graph-theoretic shortest-path distances, while keeping all vertex boxes disjoint. The distances in the resulting drawing $D(\graph)$ hence capture both the graph structure and the space required for the final rendering of the vertices. \stepthree computes a short labeled support $\support$ for $\hypergraph$ using the distances in $D(\graph)$. \stepfour uses a rectilinear graph layout algorithm to create a drawing $D(\support)$ of $\support$, which again represents the vertices by rectangles. The final \stepfive renders the hypergraph $\hypergraph$ using Kelp-style visuals~\cite{dinkla2012kelpdiagrams} on top of $D(\support)$; the necessary space for the enclosing geometries and edges is automatically allocated by $D(\support)$ thanks to the vertex boxes.

In \autoref{sec:pipeline} we describe each step of the GraphSets pipeline in greater detail and in \autoref{sec:evaluation} we visually compare the results of GraphSets to the state-of-the-art of abstract set visualization. Here we focus on set visualizations that use enclosing shapes or connecting geometries. Such visualizations are generally not able to represent truly large set systems in a readable manner; alternative visualizations using matrix representations or other more compact encodings are a better option \cite{lex2014upset,sadana2014onset,rodgers2015lineardiagrams,valdivia2019paohvis}. The ILP based techniques (MosaicSets, BlockSets, and RectEuler) are forced to split sets and duplicate elements already for medium data sets and cannot finish computations within 10 min for our larger data sets. There is no available implementation for ``Untangling Euler Diagrams'' so we can compare only against existing figures. Furthermore, ``Untangling'' splits sets by design. Both MetroSets and our GraphSets can compute a single connected visualization for any set system within seconds. However, as mentioned earlier, MetroSets uses path supports and a layout style inspired by metro maps. As set system sizes increase, the display space requirements of MetroSets grow rapidly due to the sparse nature of its layout, and readability quickly becomes an issue. We can hence conclude that 
GraphSets provides a effective and efficient way to visualize abstract sets systems in a compact and readable manner. Our pipeline competes with, and frequently out-performs the state-of-the-art.

\section{The GraphSets pipeline}\label{sec:pipeline}

The input to our pipeline is hypergraph $\hypergraph = (V, S)$. We assume that each vertex and each hyperedge has a (small) rectangular label such as a word, name or icon, and hyperedges have an associated color.
The outcome of the pipeline is a drawing of $\hypergraph$: a position for each of the labels of the vertices and hyperedges and, for each hyperedge, a geometric shape that encloses exactly the labels of the vertices that it contains, drawn with the associated color.

Elements that have the same set memberships are indistinguishable from a layout perspective and are best placed close together in the visualization for readability.
Hence, we work with the \emph{zones} of~$\hypergraph$: groups of elements that belong to exactly the same sets. In the remainder, we assume that $\hypergraph$ has been preprocessed into zones: each of its vertices has a unique set of incident hyperedges and an associated collection of labels.

\phantomsection
\label{sec:represent}
\subsection*{Step 1: Represent the hypergraph as a graph}
We want to leverage existing graph drawing methods for our pipeline. Our first step hence turns the hypergraph $\hypergraph$ into a graph~$\graph$. 
There are two well established options to do so: a bipartite representation or the clique graph of $\hypergraph$ (see e.g. \cite{di2022six}). The bipartite representation introduces an additional vertex for each hyperedge. Every other vertex $v$ is connected to the vertices representing the hyperedges $v$ is part of. The clique graph $\graph$ of a hypergraph $\hypergraph$
has the same vertex set as $\hypergraph$ and an edge between any two vertices that share a hyperedge in $\hypergraph$. That is, $\graph$ has a clique for each hyperedge in $\hypergraph$. 
The bipartite representation by design introduces new vertices which are not set elements. Furthermore, two vertices which belong to the same set are not directly connected via an edge, but only via the hyperedge vertex. We want to be able to visualize comparatively large set systems in a compact manner. Furthermore, our downstream techniques need the graph to encode the structure of $\hypergraph$ as directly as possible with its graph distances. Hence we choose the clique graph $\graph$ to represent $\hypergraph$.

\phantomsection\label{sec:drawgraph}
\subsection*{Step 2: Draw the graph}

We want to use the vertex locations computed in this step to infer a good support for $\hypergraph$ in \stepthree.  As such, our first requirement is that the layout algorithm should be able to position vertices such that distances in this layout correspond to graph distances. Furthermore, we want to already reserve the necessary space to later draw the enclosing shapes of each set. We hence represent each vertex $v$ of $\graph$ by a rectangle that is sized according to its number of incident hyperedges. We also need to reserve space to draw the labels of the sets.
We assign each set label to a vertex $v$ of its set. 
We pick a vertex $v$ where the set will be the top-most set in the rendering, if possible, and choose a vertex $v$ that is contained in as few other sets as possible.
We add the space of the label to the box of $v$; we render labels either above or below the zone, so the height of the box will increase and the width may increase if the set label is longer than those in the zone.
Our second requirement is thus that the layout algorithm needs to be able to handle rectangular vertices of different sizes and place them disjointly.
The force-directed layout algorithm by Kamadai Kawai~\cite{kamada1989algorithm} satisfies both our requirements.

Kamada-Kawai uses a random seed; two runs with the same seed will produce the same layout, but different seeds are likely to produce different layouts. The vertex positions computed via Kamada-Kawai influence all later parts of the pipeline. Since 
our complete pipeline can be executed in a fraction of a second, we generally run multiple iterations and choose the one with the most compact final drawing.

\phantomsection\label{sec:support}
\subsection*{Step 3: Compute support}

We now compute a labeled support $\support$ for $\hypergraph$. Computing a shortest support of a hypergraph is NP-hard~\cite{du1988matroids}; we hence use the \textsc{MSTIteration} heuristic described by Castermans et al. \cite{castermans2019short}. 
Their method iteratively computes a Euclidean minimum spanning tree of the vertices in each set. Edges used often in previously computed spanning trees are assigned cost 0 and hence will be included in the spanning tree for free. The method iterates through all hyperedges $|S|$ times, where $|S|$ is the number of hyperedges, and guarantees a $|S|$-approximation.
We note that the support $\support$ may be non-planar; in fact, given the iterative nature of the construction, edges within a single spanning tree might intersect.

\phantomsection\label{sec:redrawgraph}
\subsection*{Step 4: Redraw the support}

The support $\support$ is the literal backbone of our set visualization. Our goal is a compact and structured visualization, hence we choose to use a rectilinear layout algorithm to draw $\support$. As before, we need a layout algorithm that can handle rectangular vertices of different sizes. The OrthoLayout algorithm implemented in the Open Graph Drawing Framework (OGDF)~\cite{ogdf} satisfies these requirements.
Also this algorithm uses a random seed, but unfortunately two runs with the same seed do not always produce the same outcome. Fortunately our pipeline (including OrthoLayout) is so fast, that we can run many iterations of our complete pipeline and pick the one with smallest maximum bounding box dimension.

\phantomsection\label{sec:render}
\subsection*{Step 5: Render the hypergraph}
We stack the enclosing shapes that represent hyperedges in order of size (in terms of the number of zones it contains), with the largest hyperedges at the bottom and the smallest at the top of the stacking. 

\mypar{Zones.}
If elements are represented as text labels, as in our figures, we sort the labels alphabetically.
We group the elements into columns such that the zone is as square as possible (see e.g. \autoref{fig:moves_huge}).
The zones are rendered within off-white rounded rectangles; each set to which a zone belongs is assigned a ring around it.

\mypar{Set labels.}
Set labels are assigned to vertices in \steptwo.
They need to be positioned above or below the zone.
During the rendering step we determine the exact position.
We consider four candidate positions: above left-aligned, above right-aligned, below left-aligned, below right-aligned.
All labels at a zone are placed at the same candidate position.
We use the position that minimizes overlap with edges.
See the `Banana' zone in \autoref{fig:fruit} for an example where the labels are right-aligned and placed below the zone.

\begin{figure*}
    \begin{subfigure}{0.3\linewidth}
        \includegraphics[width=\linewidth]{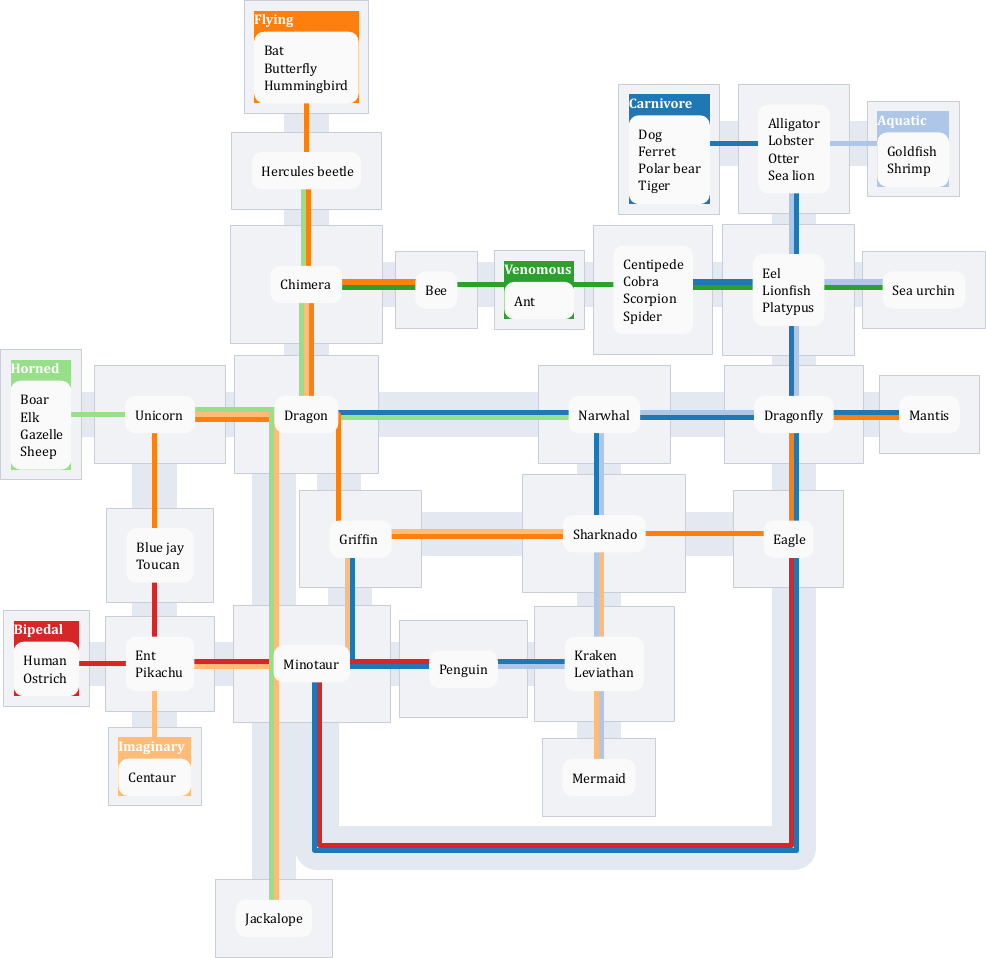}
        \caption{Drawing of support, $D(\support)$.}
    \end{subfigure}
    \hfill
    \begin{subfigure}{0.3\linewidth}
        \includegraphics[width=\linewidth]{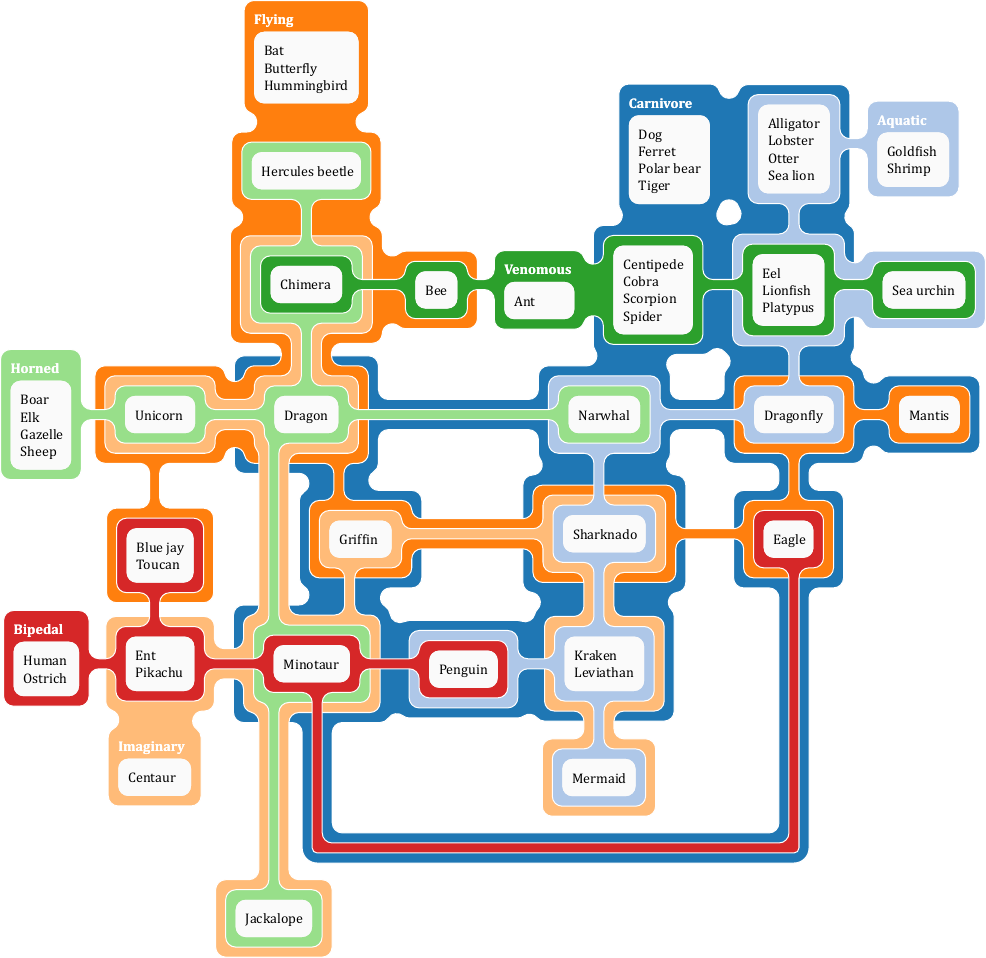}
        \caption{Base rendering.}
    \end{subfigure}
    \hfill
    \begin{subfigure}{0.3\linewidth}
        \includegraphics[width=\linewidth]{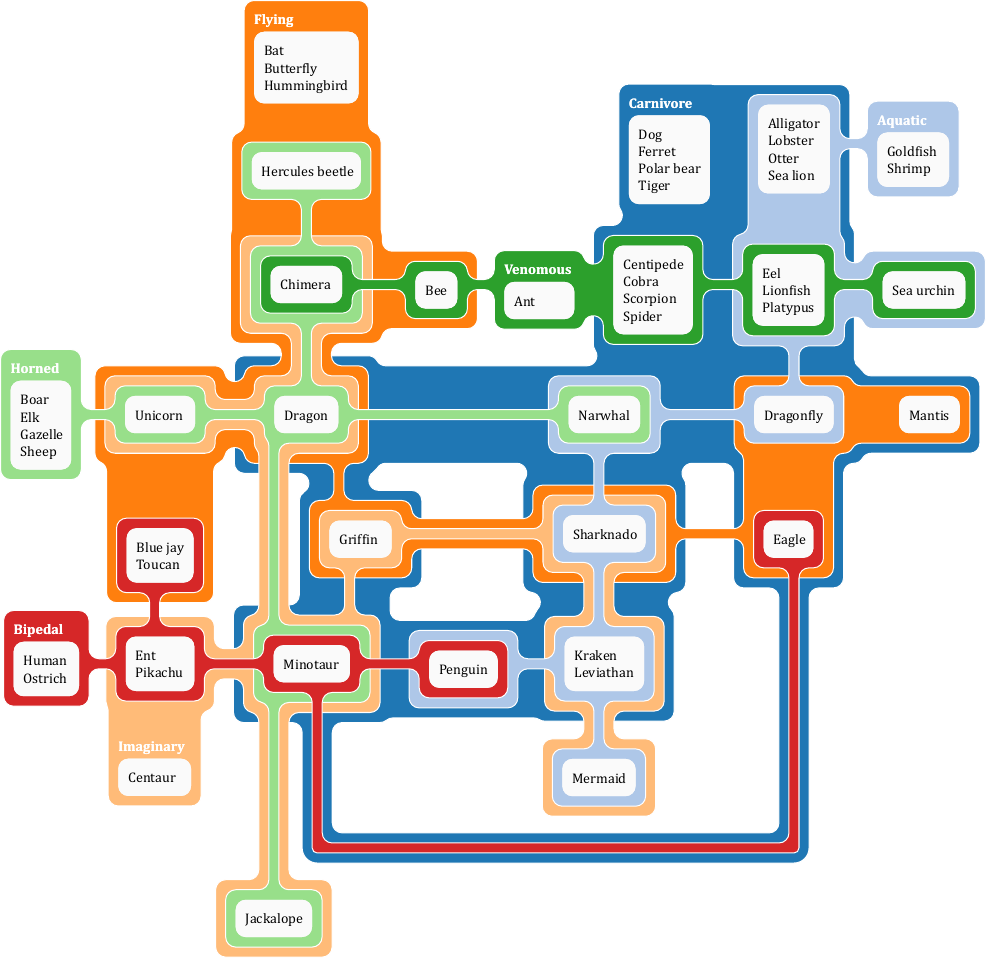}
        \caption{Widened edges.}
    \end{subfigure}

    
    \begin{subfigure}{0.3\linewidth}
        \includegraphics[width=\linewidth]{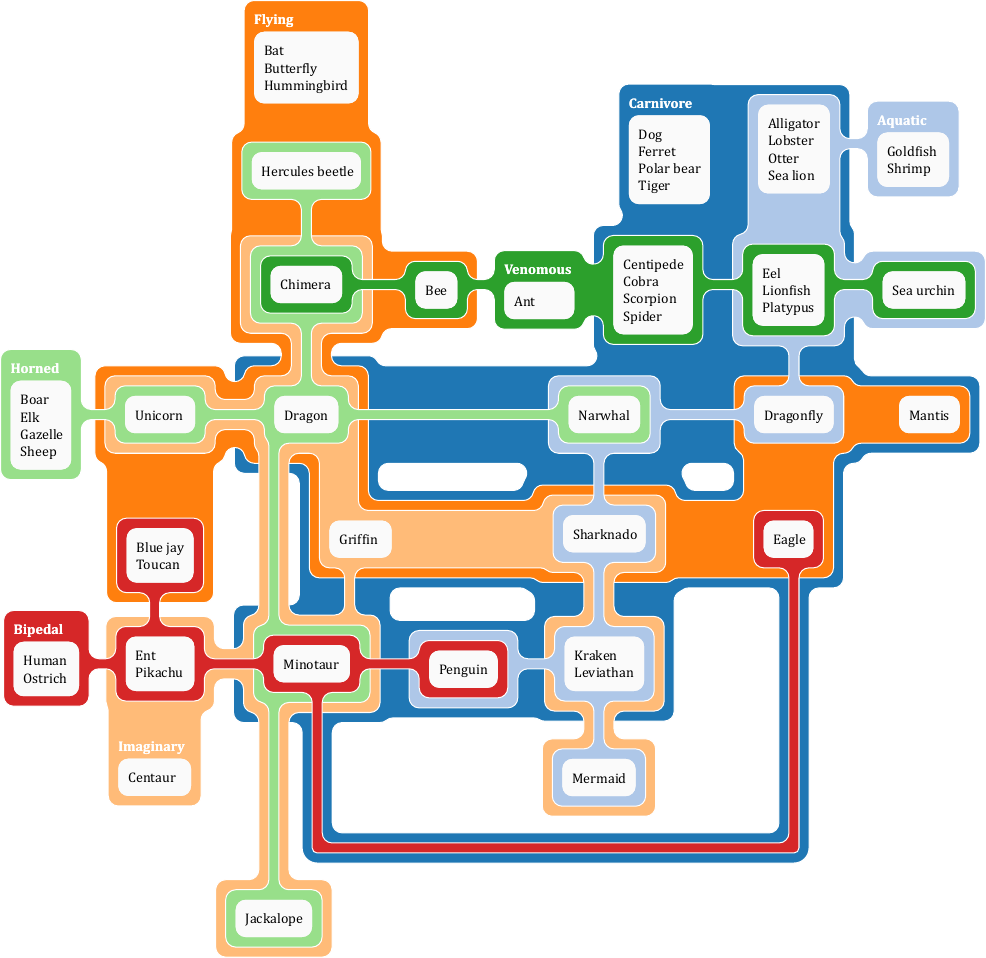}
        \caption{Added free wide edges.}
    \end{subfigure}
    \hfill
    \begin{subfigure}{0.3\linewidth}
        \includegraphics[width=\linewidth]{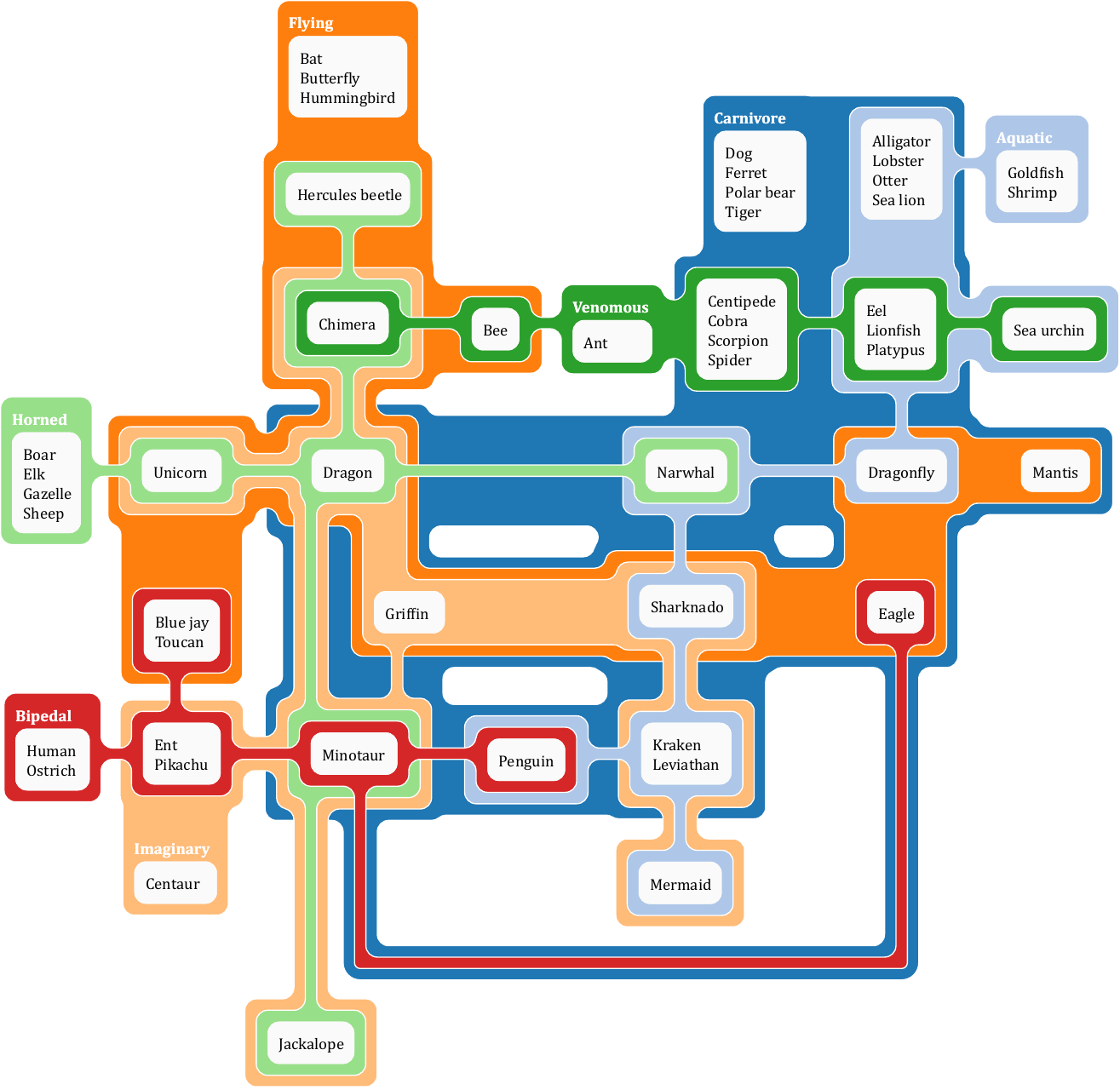}
        \caption{Close almost-cycles.}
    \end{subfigure}
    \hfill
    \begin{subfigure}{0.3\linewidth}
        \includegraphics[width=\linewidth]{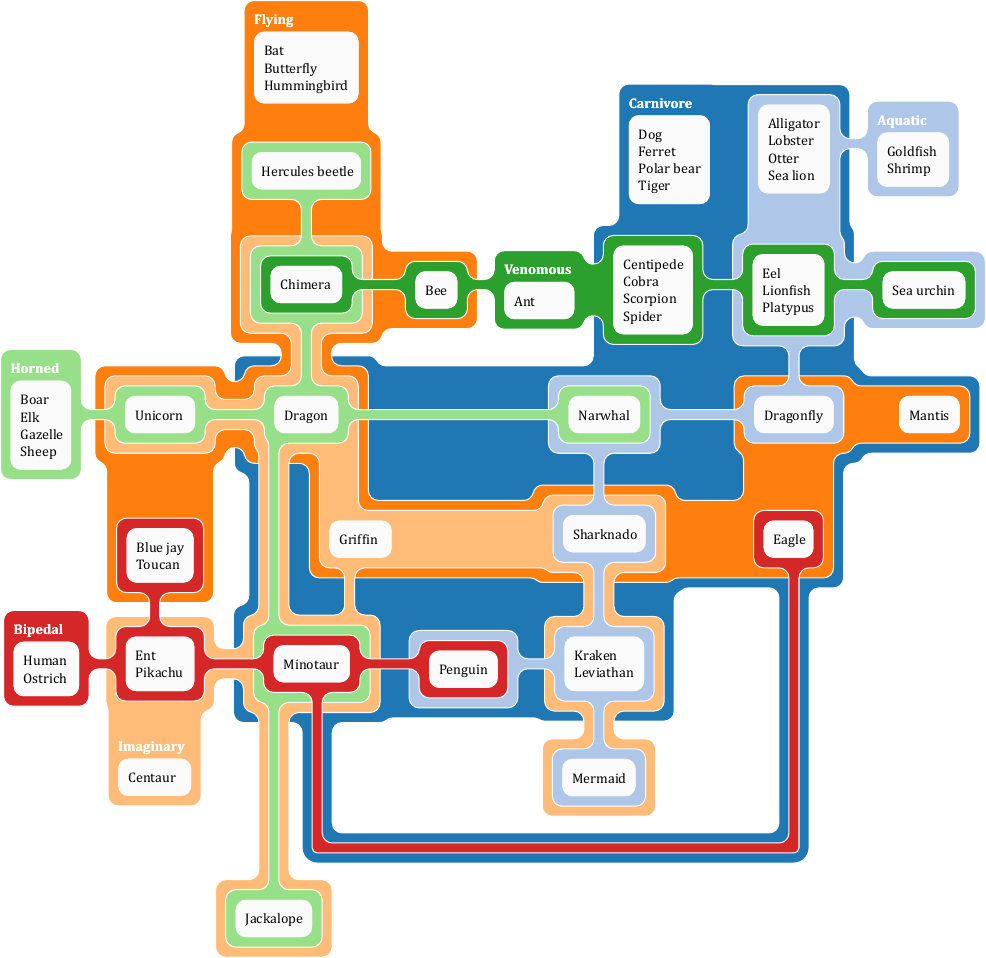}
        \caption{Fill cycles.}
    \end{subfigure}

    \caption{Rendering steps of GraphSets on the ``Animals'' dataset of RectEuler~\cite{paetzold2023recteuler}.}
    \label{fig:rendering-steps}
\end{figure*}

\mypar{Enclosing shapes.}
Enclosing shapes consist of a rounded rectangle at every zone that belongs to the corresponding hyperedge and thick edges derived from the support.
We compute the union, smooth the result, and color it appropriately.
%
To better visually group zones that belong to the same set and reduce the visual complexity of the drawing, we optionally widen them.
This has several steps, which are illustrated in \autoref{fig:rendering-steps}.
We widen straight edges if they do not cover the boundary of another enclosing shape or another node.
We add sets to existing support edges if this would lead to a wide edge.
Lastly, we fill cycles using similar rules as KelpFusion~\cite{meulemans2013kelpfusion}; we add short extra support edges if this would create a filled cycle.

\begin{table}[b]
  \centering
  \vspace{-2\baselineskip}
  \caption{Datasets, sorted on the number of elements. The depth of an
    element is the number of sets it belongs to.}
  \label{tab:datasets}
  \begin{tabular}{@{}lrrrr@{}}
    \toprule
    Dataset & Elements & Sets & Zones & Max.\ depth \\
    \midrule
    Fruit                 &   10 &  9 &   9 &  5 \\
    Person                 &   25 &  8 &  15 &  5 \\
    Shakespeare 10 plays &   61 & 10 &  31 &  8 \\
    Magic                 &  112 & 12 &  27 &  4 \\
    Shakespeare 20 plays  &  182 & 20 & 102 & 19 \\
    GBM mutations 10 sets &  243 & 10 & 100 &  8 \\
    movies 10 genres      & 3\,735 & 10 & 100 &  5 \\
    \bottomrule
  \end{tabular}
\end{table}

\section{Visual comparison}\label{sec:evaluation}

In this section we compare GraphSets to the state-of-the-art of set visualizations on increasingly larger datasets (see \autoref{tab:datasets}). In particular, we compare against MosaicSets~\cite{rottmann2022mosaicsets}, BlockSets~\cite{novakova2025blocksets}, RectEuler~\cite{paetzold2023recteuler}, and MetroSets~\cite{jacobsen2021metrosets} for all datasets where their computations returned a visualization with a single component in under 10 minutes. We compare to ComED from ``Untangling Euler Diagrams''~\cite{riche2010untangling} and LineSets~\cite{alper2011design} only on those datasets that were included in the respective papers; neither the original datasets nor the code are available. To facilitate a comparison on a sizable dataset, we used GenAI to reconstruct the Shakespeare dataset used in both papers. 

Since both Kamada-Kawai and OrthoLayout have a random component, we run many iterations of our pipeline and choose the one that minimizes the size of the bounding box; the figures state the number of iterations and the total running time for the larger datasets. For the smaller datasets we ran $1\,000$ iterations in just a few seconds. See \url{https://github.com/tue-alga/set_visualization} for code and datasets.

\begin{figure*}[t]
    \begin{subfigure}{0.3\linewidth}
        \centering
        \includegraphics[width=\linewidth,height=\linewidth,keepaspectratio]{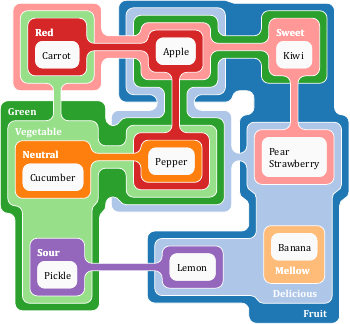}
        \caption{GraphSets}
    \end{subfigure}
    \hspace{.05\linewidth}
    \begin{subfigure}{0.3\linewidth}
        \centering
        \includegraphics[width=\linewidth,height=\linewidth,keepaspectratio]{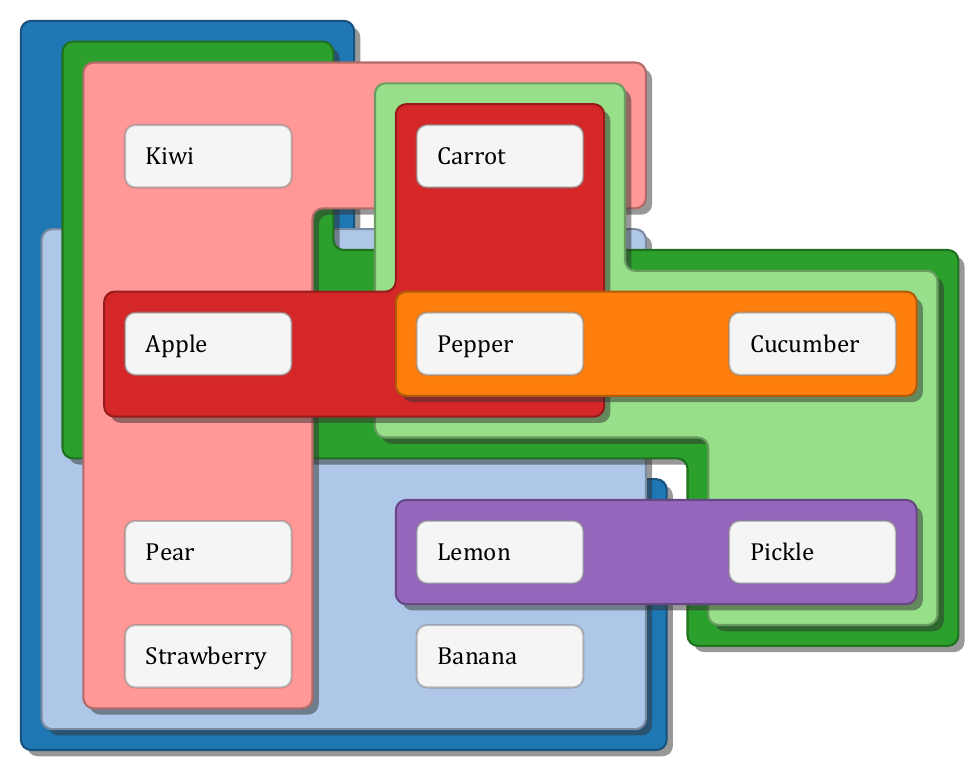}
        \caption{BlockSets~\cite{novakova2025blocksets}}
    \end{subfigure}\\

    \vspace{-.5\baselineskip}

    \begin{subfigure}{0.3\linewidth}
        \centering
        \includegraphics[width=\linewidth,height=\linewidth,keepaspectratio]{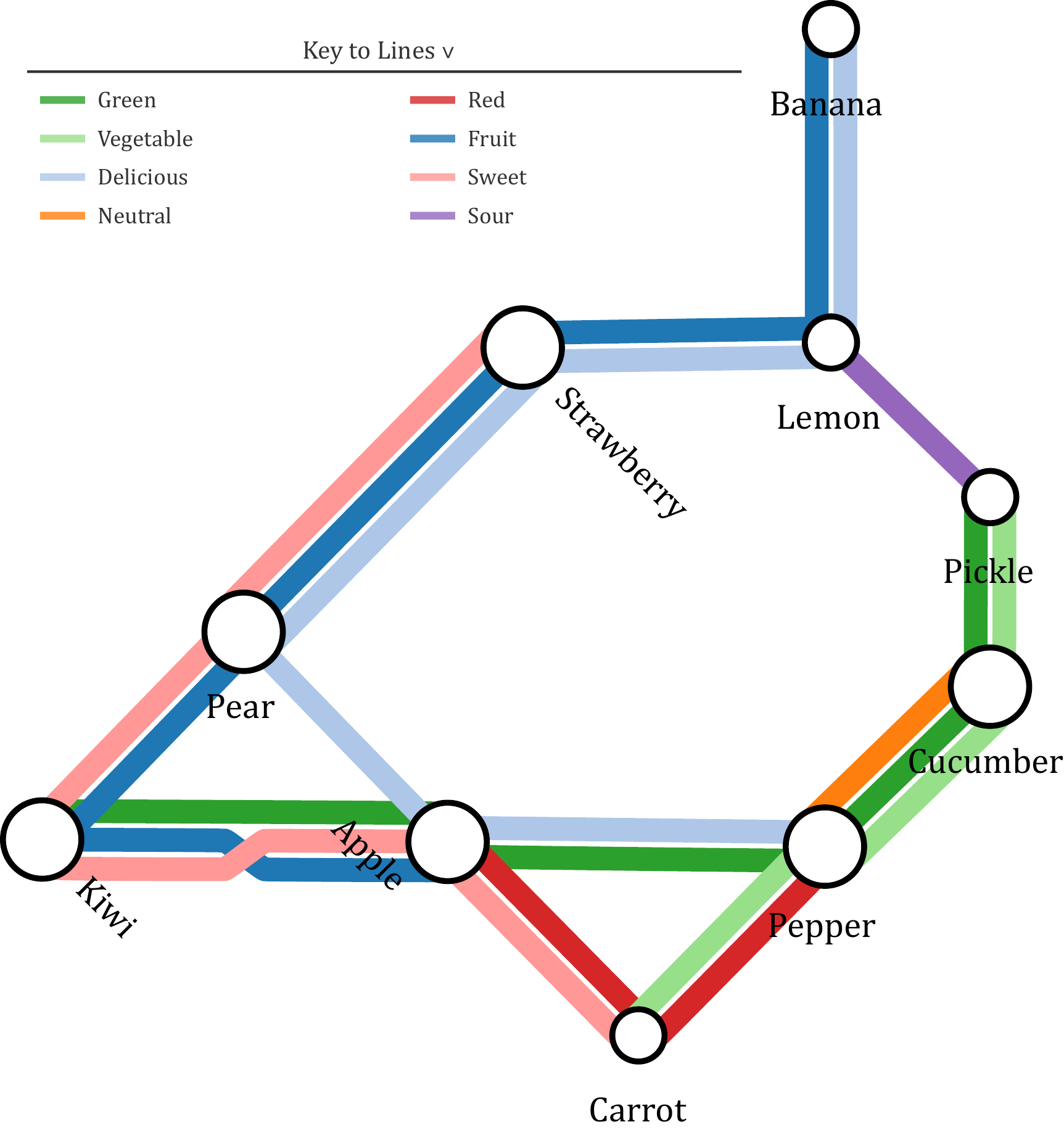}
        \caption{MetroSets~\cite{jacobsen2021metrosets}}
    \end{subfigure}
    \hfill 
    \begin{subfigure}{0.3\linewidth}
        \centering
        \includegraphics[width=\linewidth,height=\linewidth,keepaspectratio]{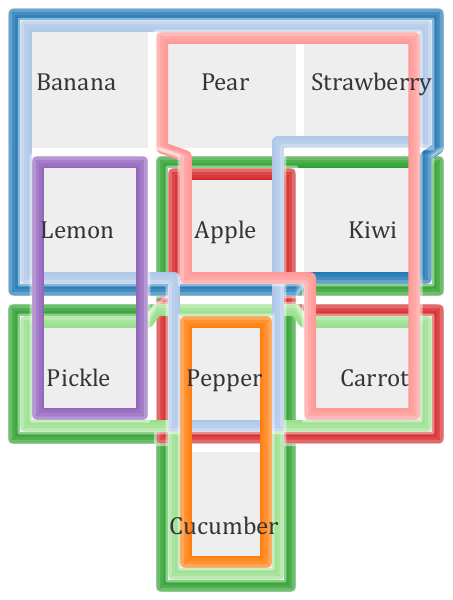}
        \caption{MosaicSets~\cite{rottmann2022mosaicsets}}
    \end{subfigure}
    \hfill
    \begin{subfigure}{0.3\linewidth}
        \centering
        \includegraphics[width=\linewidth,height=\linewidth,keepaspectratio]{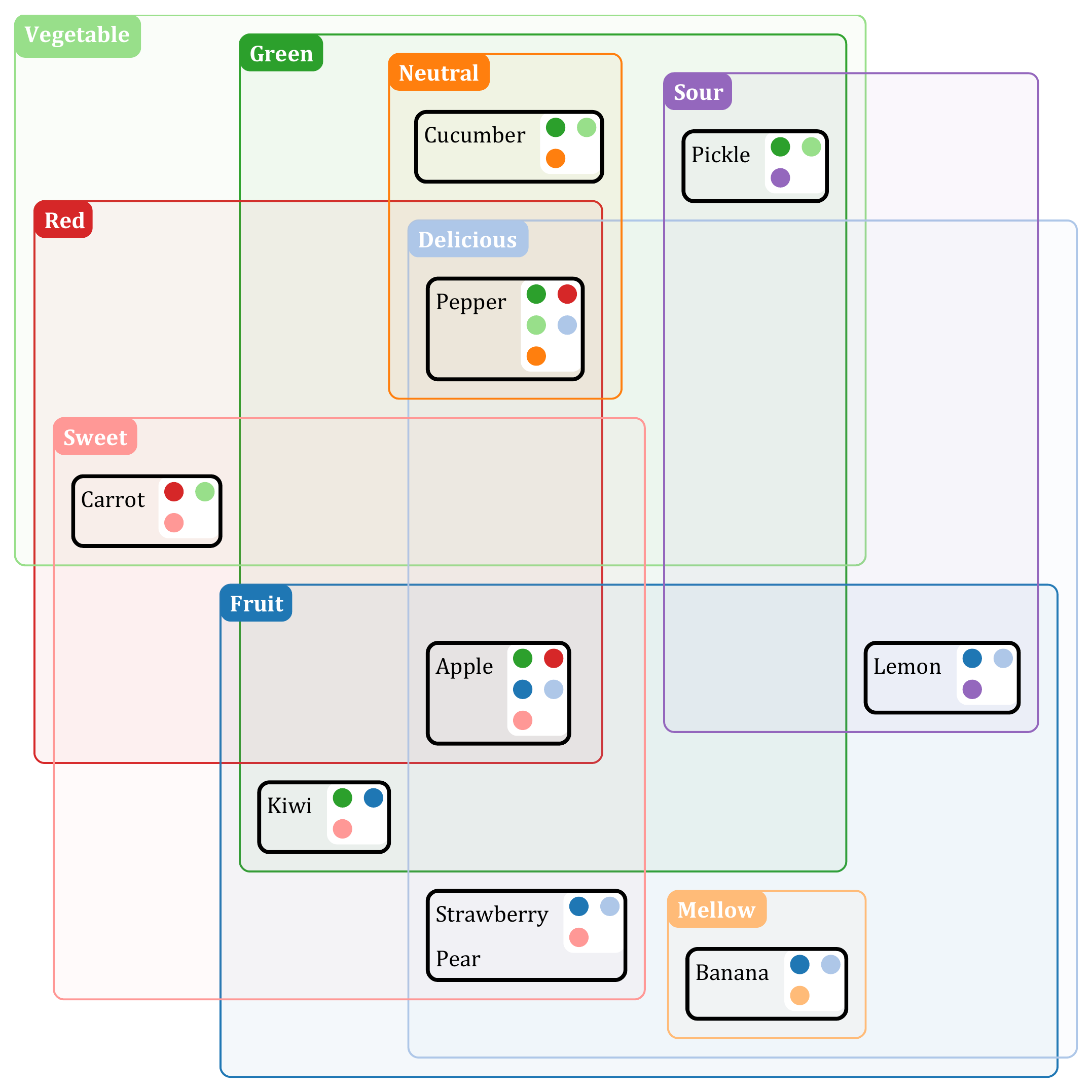}
        \caption{RectEuler~\cite{paetzold2023recteuler}}
    \end{subfigure}
    
    \caption{``Fruit'' dataset from RectEuler~\cite{paetzold2023recteuler}; also used in our teaser. BlockSets, MetroSets, and MosaicSets do not draw the singleton set ``Mellow''. Each set is assigned the same color for all visualizations. We use the ``balanced'' MetroSets preset, the MSE objective for the MosaicSets ILP, orthoconvex shapes for BlockSets.}
    \label{fig:fruit-comparison}
\end{figure*}

\begin{figure*}
    \begin{subfigure}{0.3\linewidth}
        \centering
        \includegraphics[width=\linewidth,height=\linewidth,keepaspectratio]{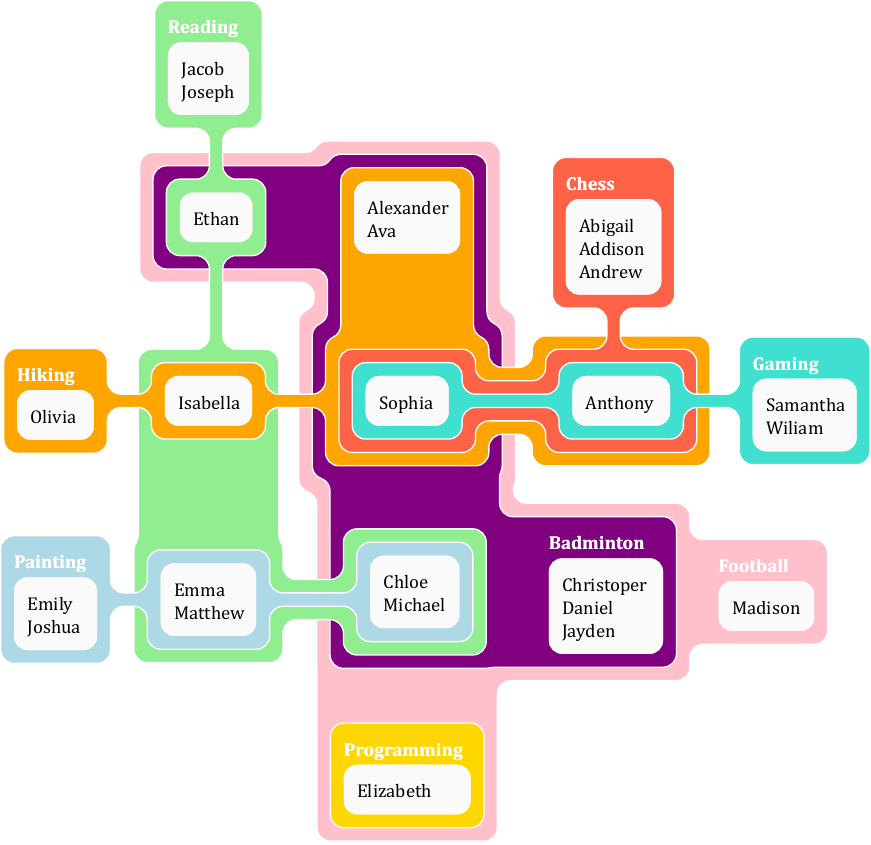}
        \caption{GraphSets. 1000 runs, 1 second} 
    \end{subfigure}
    \hfill
    \begin{subfigure}{0.3\linewidth}
        \centering
        \includegraphics[width=\linewidth,height=\linewidth,width=\linewidth,height=\linewidth,keepaspectratio]{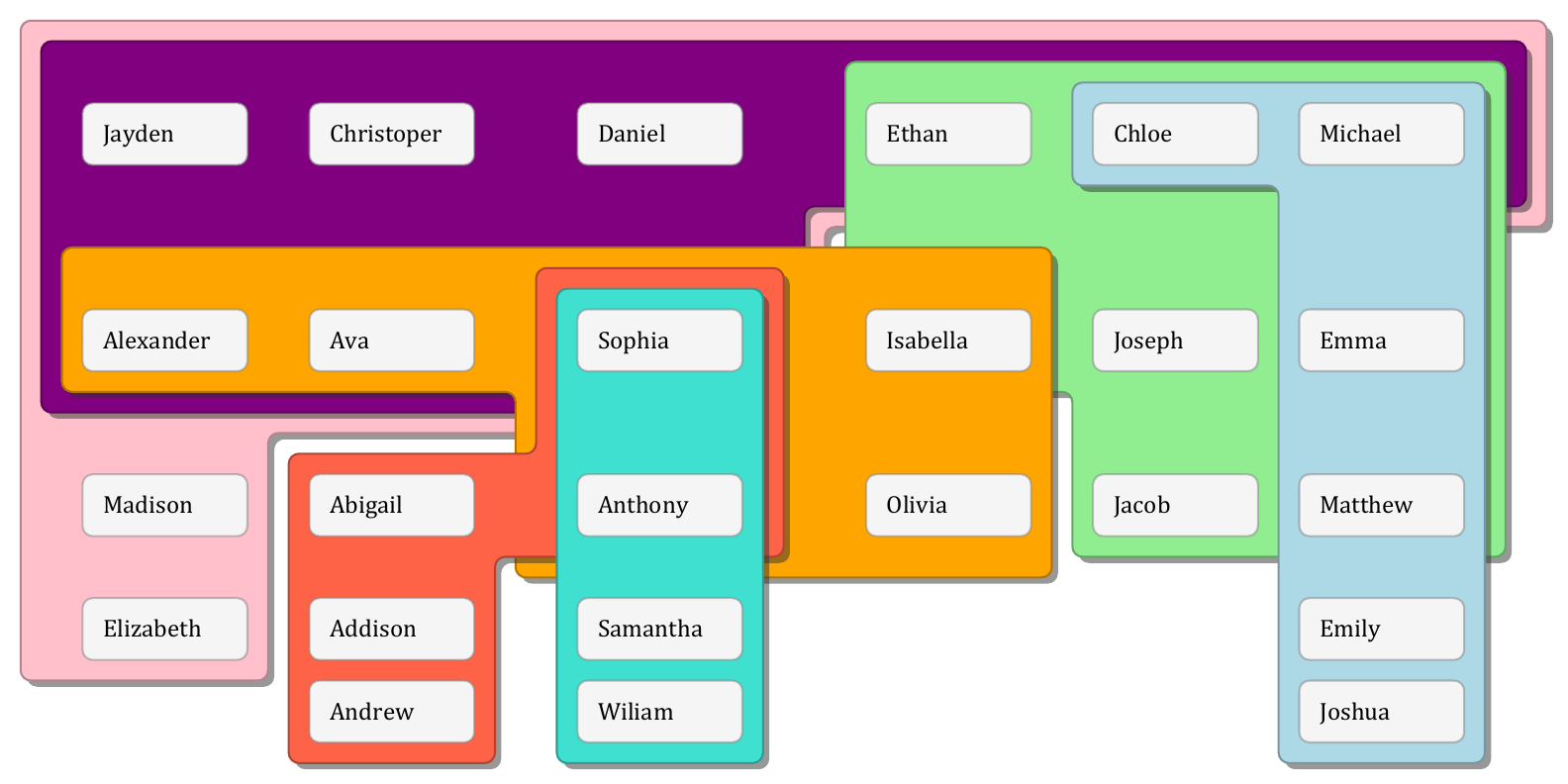}
        \caption{BlockSets~\cite{novakova2025blocksets}}
    \end{subfigure}
    \hfill
    \begin{subfigure}{0.3\linewidth}
        \centering
        \includegraphics[width=\linewidth,height=\linewidth,keepaspectratio]{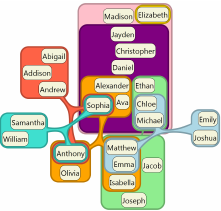}
        \caption{ComED~\cite{riche2010untangling}}
    \end{subfigure}
    
    \vspace{.5\baselineskip}
    
    \begin{subfigure}{0.3\linewidth}
        \centering
        \includegraphics[width=\linewidth,height=\linewidth,keepaspectratio]{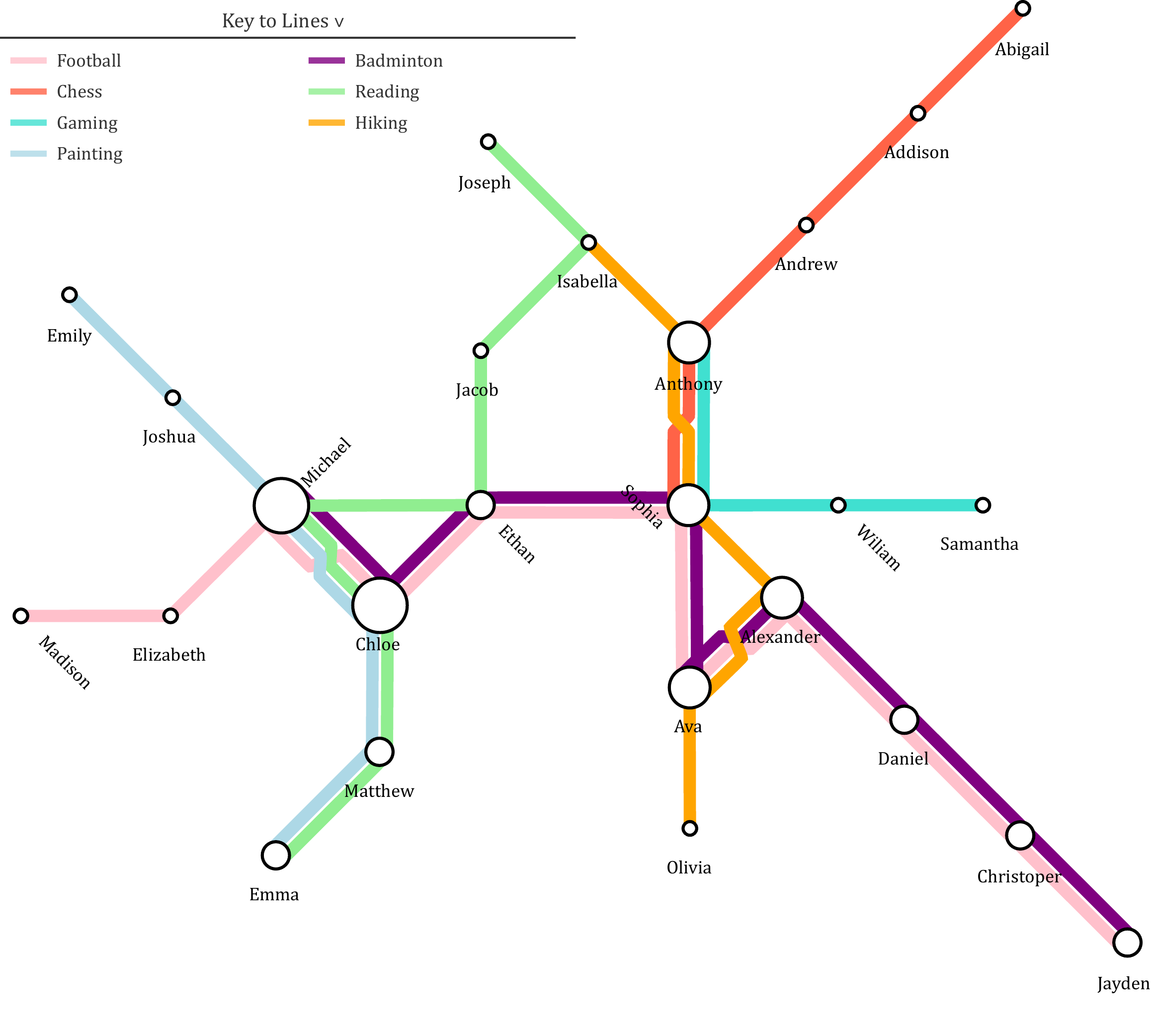}
        \caption{MetroSets~\cite{jacobsen2021metrosets}}
    \end{subfigure}
    \hfill 
    \begin{subfigure}{0.3\linewidth}
        \centering
        \includegraphics[width=\linewidth,height=\linewidth,keepaspectratio]{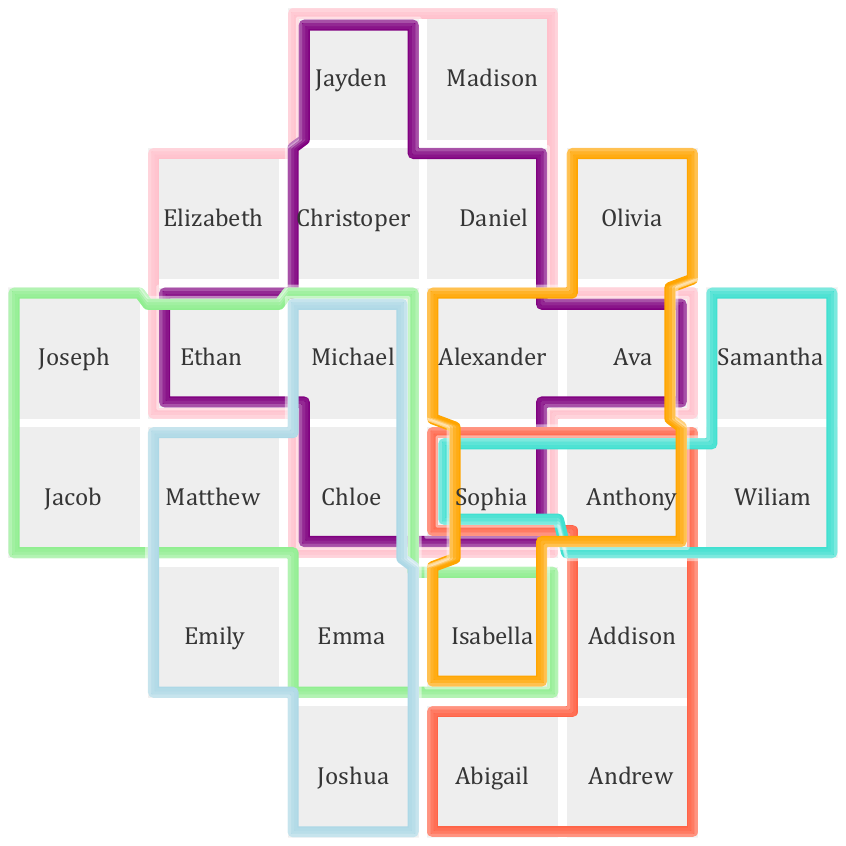}
        \caption{MosaicSets~\cite{rottmann2022mosaicsets}}
    \end{subfigure}
    \hfill
    \begin{subfigure}{0.3\linewidth}
        \centering
        \includegraphics[width=\linewidth,height=\linewidth,keepaspectratio]{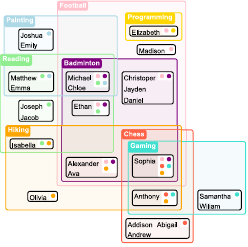}
        \caption{RectEuler~\cite{paetzold2023recteuler}}
    \end{subfigure}
    \caption{``Person''  from ``Untangling Euler Diagrams''~\cite{riche2010untangling} and RectEuler~\cite{paetzold2023recteuler}.  BlockSets, MetroSets, and MosaicSets do not draw the singleton set ``Programming''. Each set is assigned the same color in all visualizations, adopted from ComED. We use the ``balanced'' MetroSets preset, the MSE objective for the MosaicSets ILP, and orthoconvex shapes for BlockSets.}
    \label{fig:persondata}
\end{figure*}

\mypar{Observations.}
On the small datasets in \autoref{fig:fruit-comparison} and \ref{fig:persondata}, GraphSets computes a good visualization that mimicks both BlockSets and typical Kelp-style rendering. It comes at a fraction of the running time that the ILP-based methods (BlockSets, MosaicSets, RectEuler) incur. Note that even for such small datasets GraphSets can be much more space efficient than RectEuler that is forced into gaps due to their restriction to enclosing rectangles (e.g. \autoref{fig:fruit-comparison}). MetroSets is comparable in efficiency, but does not effectively use space, and requires label placement, which in their current implementation leaves room for improvement.

\begin{figure*}
    \centering
    \begin{subfigure}{0.3\textwidth}
        \centering
        \includegraphics[width=\linewidth,height=\linewidth,keepaspectratio]{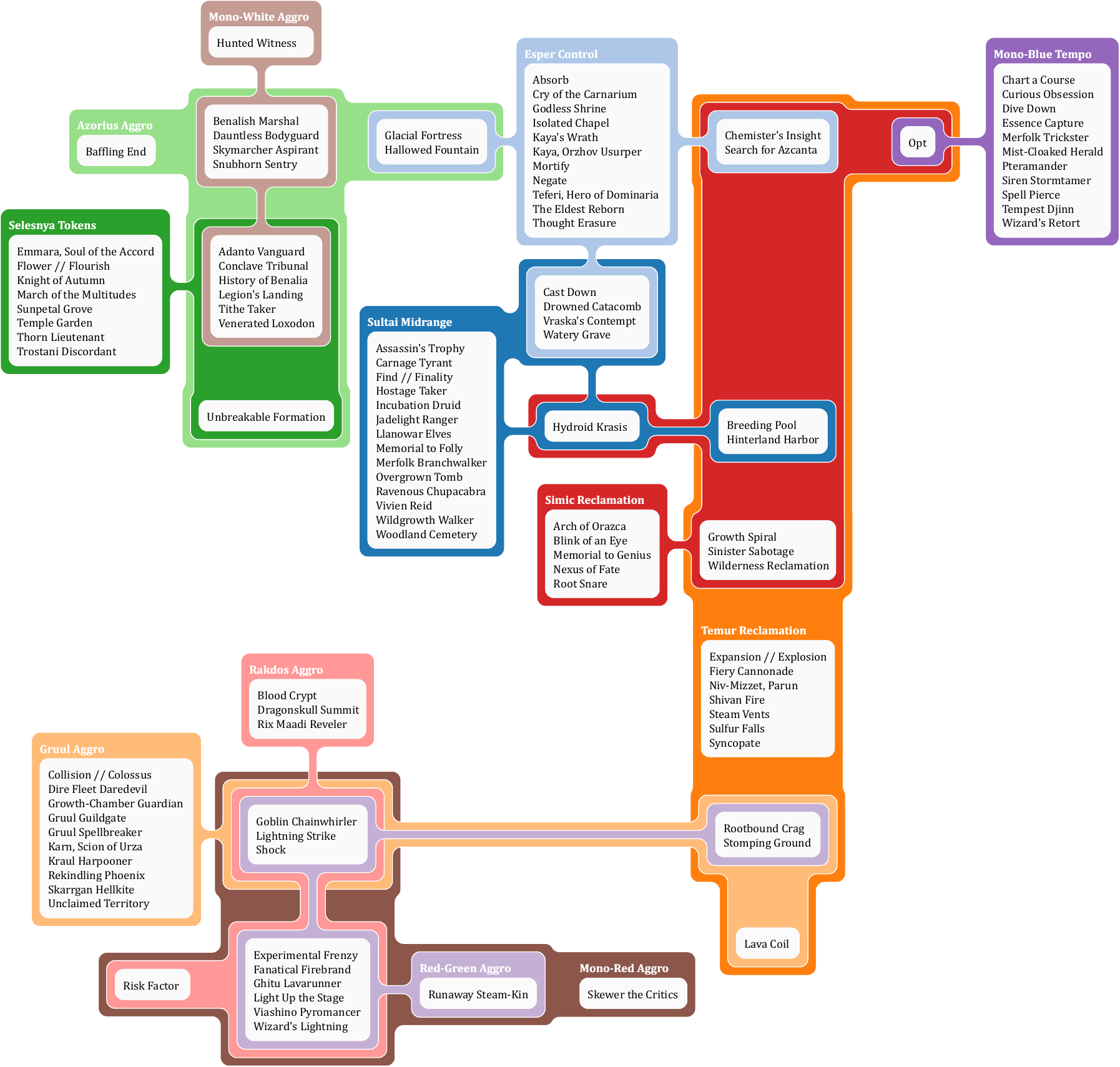}
        \caption{GraphSets. 10.000 runs in under 10\,s}
    \end{subfigure}
    \hfill
    \begin{subfigure}{0.3\textwidth}
        \centering
    \includegraphics[width=\linewidth,height=\linewidth,keepaspectratio]{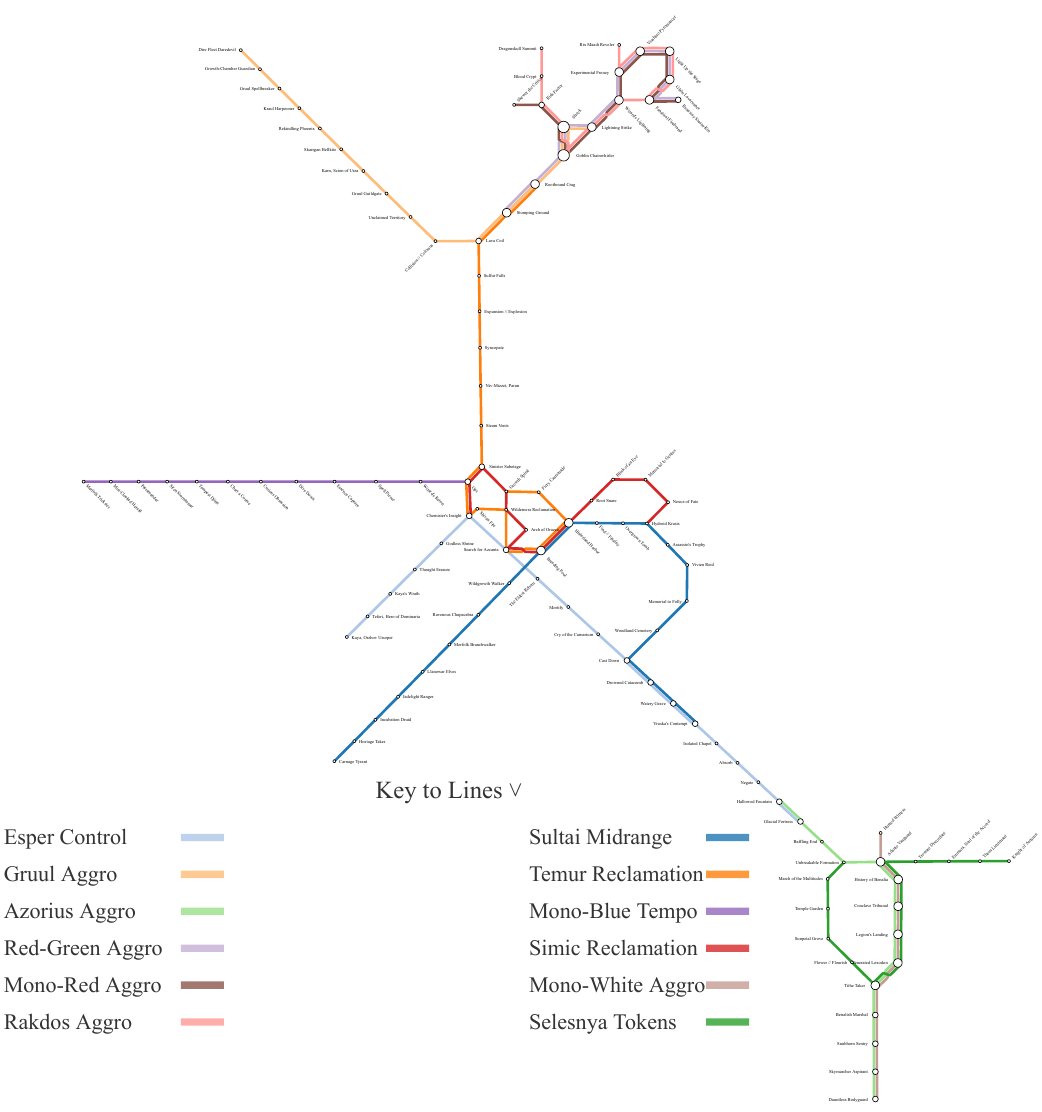}
        \caption{MetroSets}
        \label{fig:magic:MetroSets}
    \end{subfigure}
    \hfill
    \begin{subfigure}{0.3\textwidth}
        \centering
        \includegraphics[width=\linewidth,height=\linewidth,keepaspectratio]{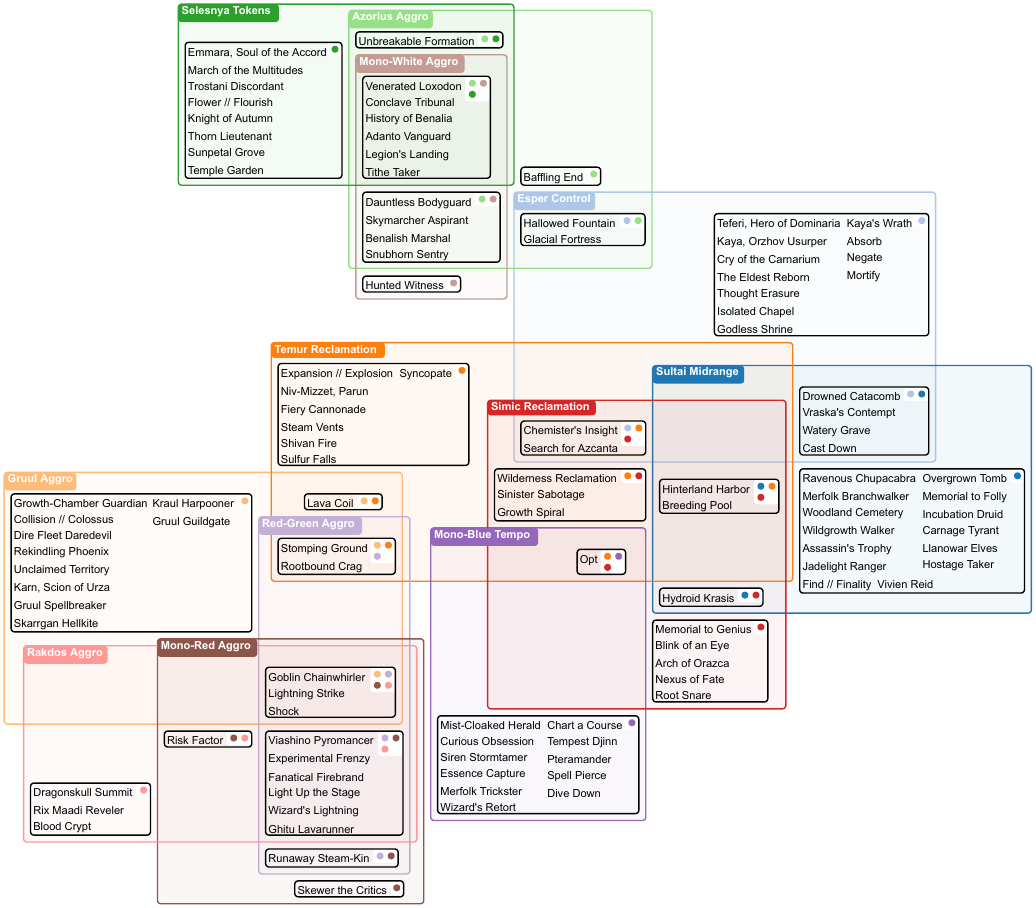}
        \caption{RectEuler~\cite{paetzold2023recteuler}}
    \end{subfigure}
    \hspace*{\fill}
    \caption{``Magic: The Gathering'' data from MetroSets~\cite{jacobsen2021metrosets}. RectEuler and MetroSets solutions as shown in the RectEuler paper. BlockSets and MosaicSets cannot find (single-component) solutions within 10 minutes. MetroSets and RectEuler visualizations from \cite{paetzold2023recteuler}, recolored to match GraphSets.}
    \label{fig:magic}
\end{figure*}

\begin{figure*}
    \centering
    \begin{subfigure}{0.3\textwidth}
        \centering
        \includegraphics[width=\linewidth,height=\linewidth,keepaspectratio]{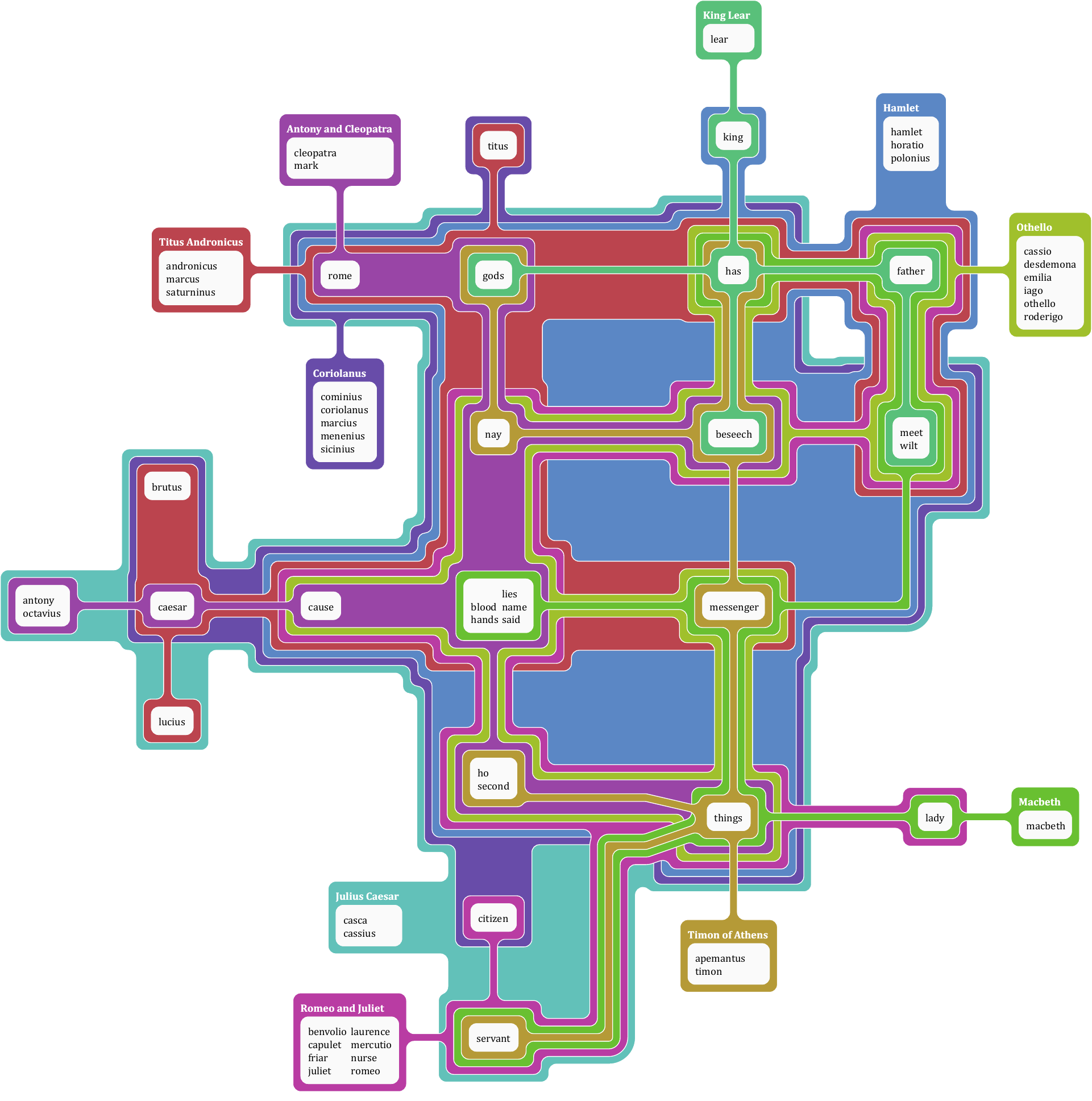}
        \caption{GraphSets. 10.000 runs in under 10\,s}
    \end{subfigure}
    \hfill
    \begin{subfigure}{0.3\textwidth}
        \centering
        \includegraphics[width=\linewidth,height=\linewidth,keepaspectratio]{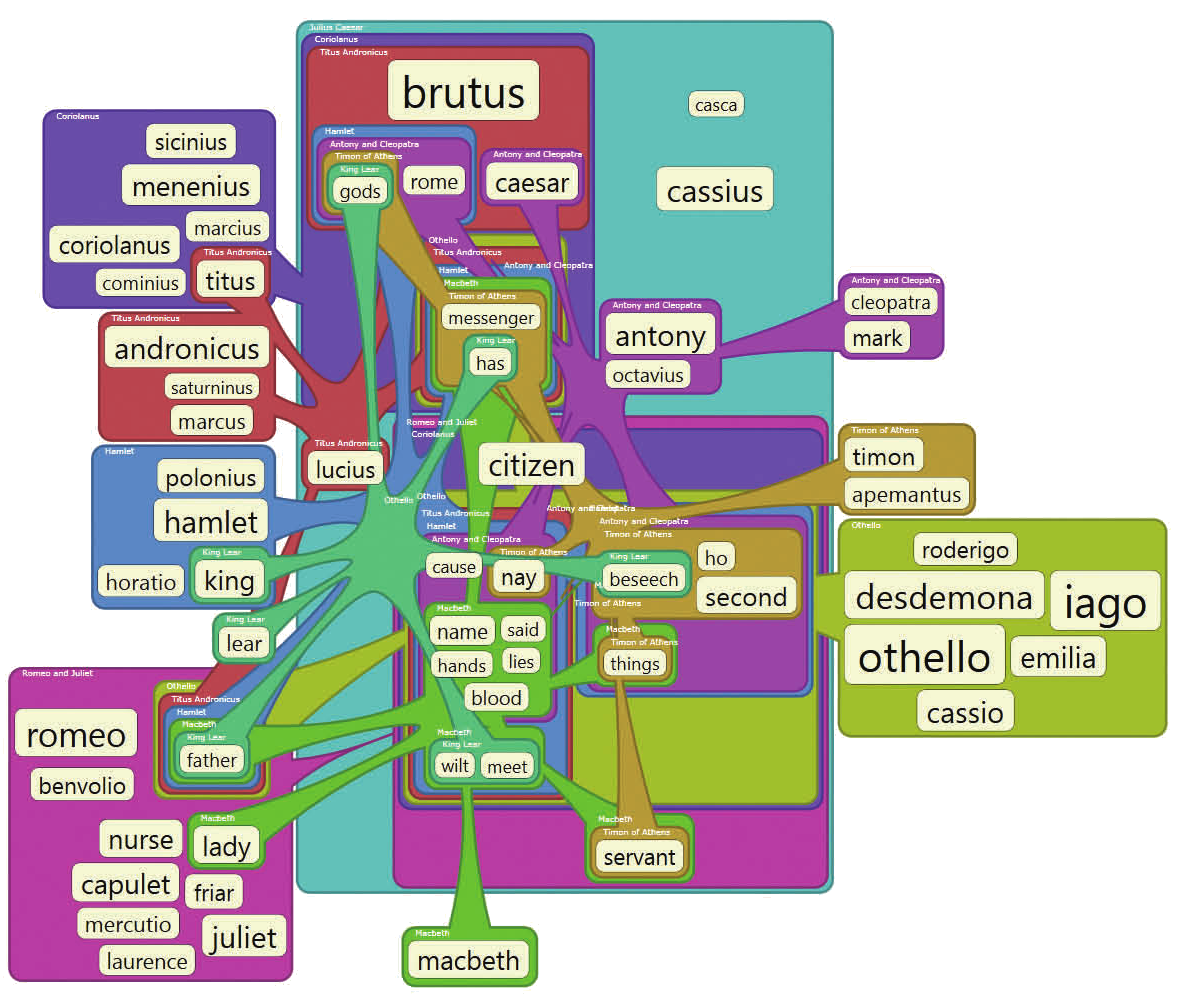}
        \caption{ComED~\cite{riche2010untangling}}
    \end{subfigure}

    \vspace{\baselineskip}
    
    \hfill
    \begin{subfigure}{0.3\textwidth}
        \centering
        \includegraphics[width=\linewidth,height=\linewidth,keepaspectratio]{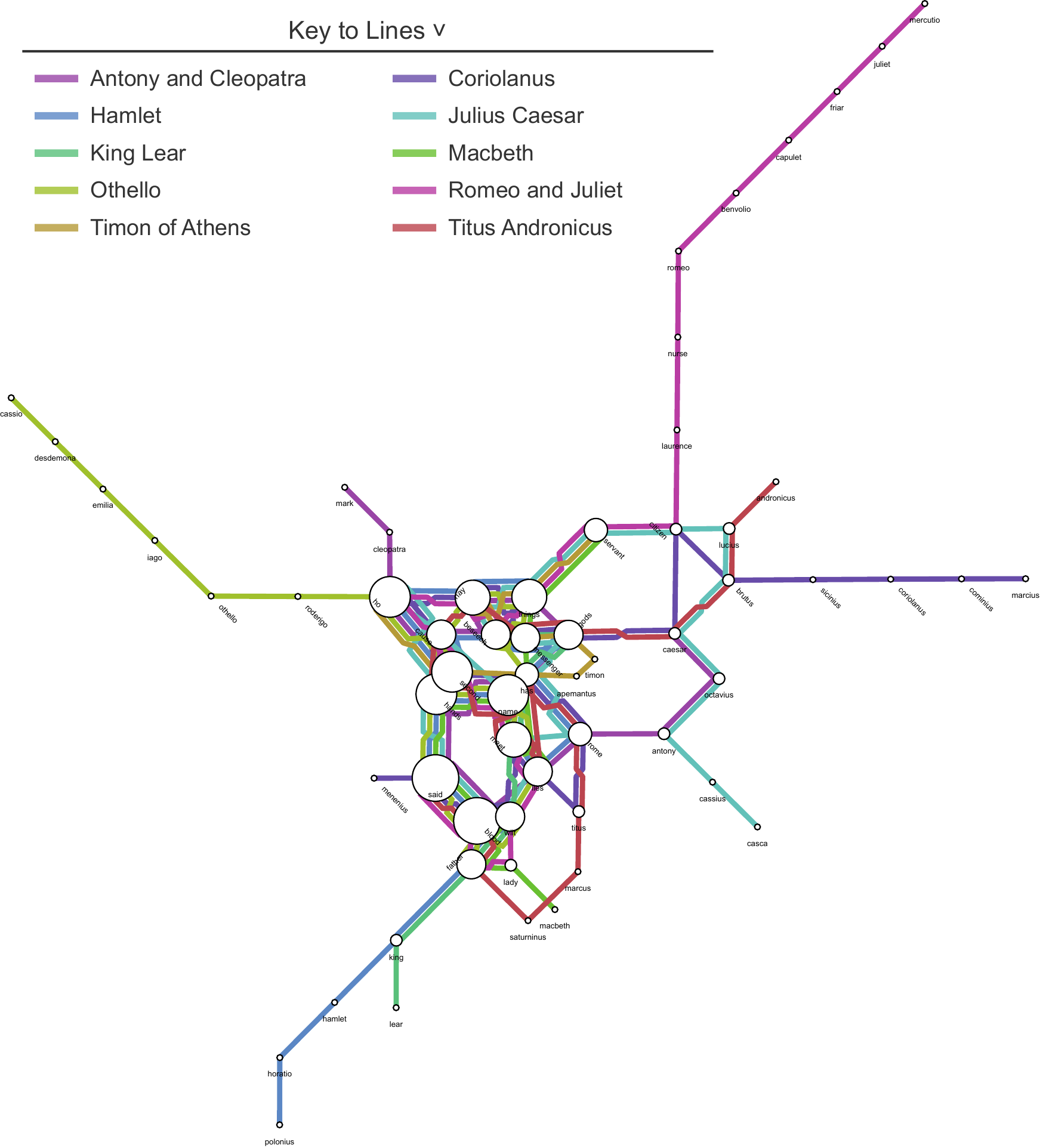}
        \caption{MetroSets}
    \end{subfigure}
    \hfill
    \begin{subfigure}{0.3\textwidth}
        \centering
        \includegraphics[width=\linewidth,height=\linewidth,keepaspectratio]{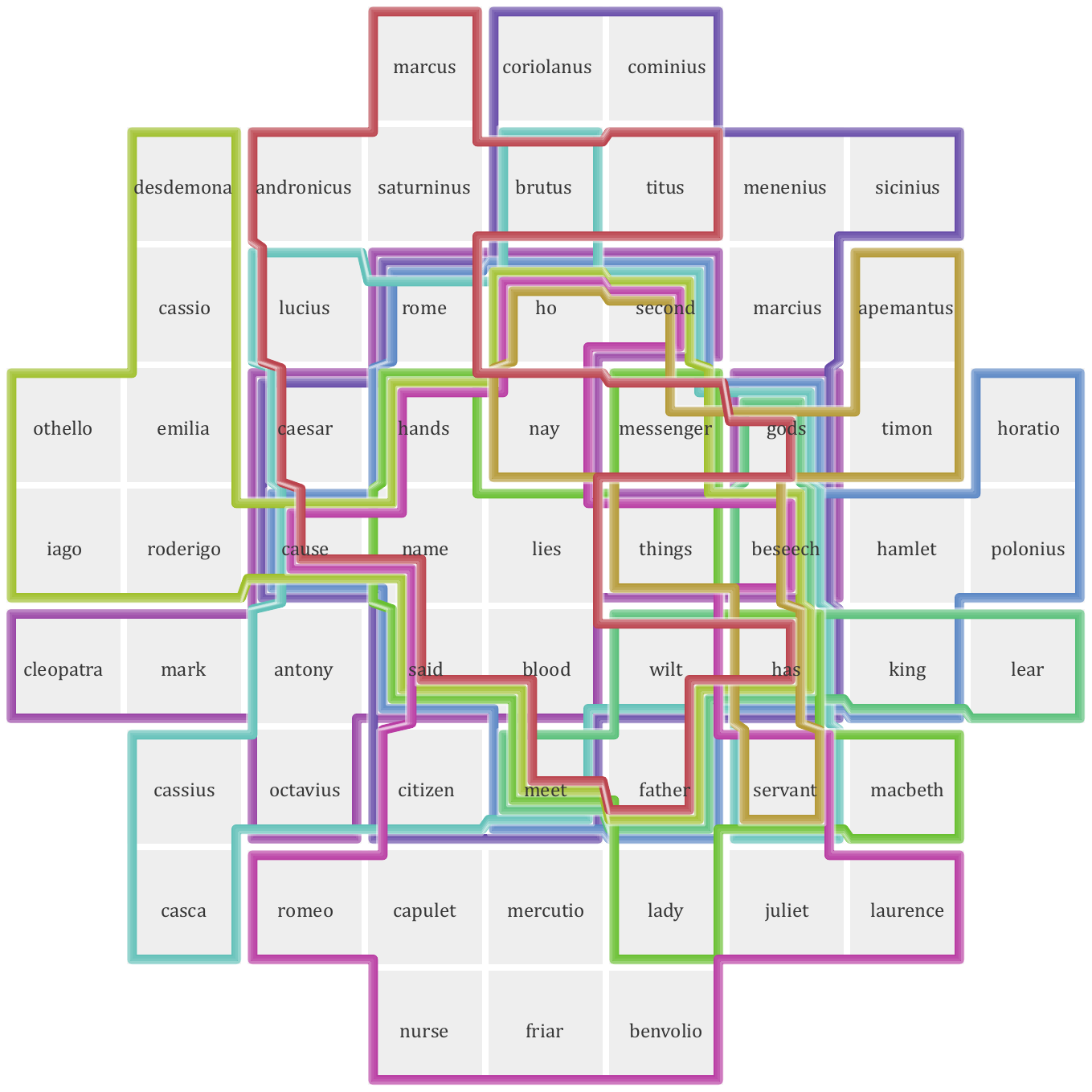}
        \caption{MosaicSets. 1.5 minutes}
    \end{subfigure}
    \hfill
    \begin{subfigure}{0.3\textwidth}
        \centering
        \includegraphics[width=\linewidth,height=\linewidth,keepaspectratio]{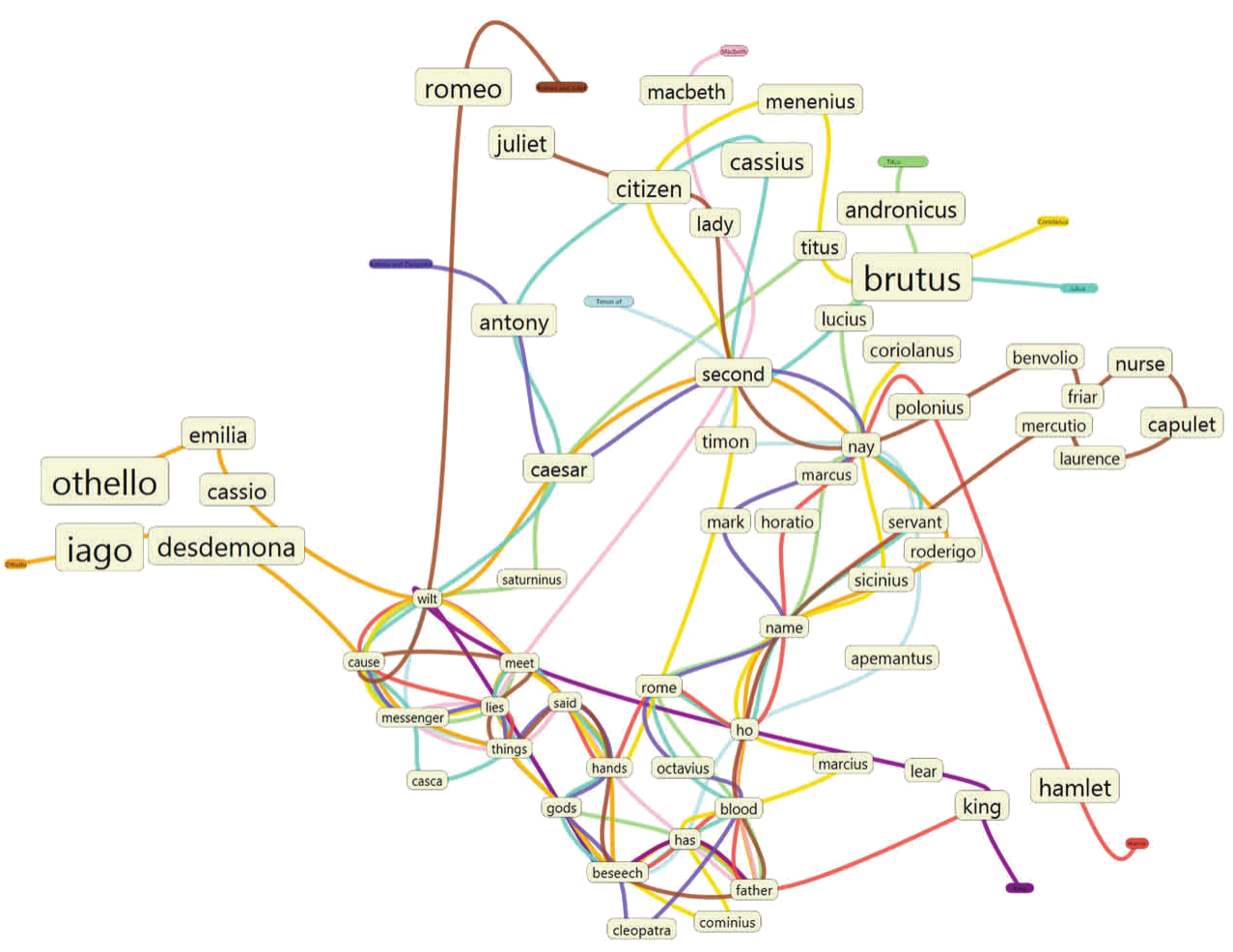}
        \caption{LineSets~\cite{alper2011design}}
    \end{subfigure}
    \hspace*{\fill}
    \caption{``Shakespeare 10'' recreated from the ComED drawing~\cite{riche2010untangling} (we note that LineSets uses slightly different data, and that there are rendering artifacts in the ComED drawing). BlockSets and RectEuler could not find a single-component solution in 10 minutes. All but LineSets (as it is a raster image) was recolored to match ComED.}
    \label{fig:shakespeare}
\end{figure*}

On the medium sized datasets in \autoref{fig:magic} and \ref{fig:shakespeare}, many of these observations carry over. The ILP-based methods are starting to take exceedingly long, and thus do not all provide a result in 10 minutes. The space inefficiency of MetroSets makes these diagrams hard to read and the elements with high depth in \autoref{fig:shakespeare} makes excessively large circles. In contrast, GraphSets maintains a compact representation with clear links, by using zones and not insisting on few bends. GraphSets also avoids the clutter and unnecessary intersections exhibited by LineSets and ComED.

\begin{figure*}
    \centering
    \begin{subfigure}{0.48\textwidth}
        \includegraphics[width=\linewidth,height=\linewidth,keepaspectratio]{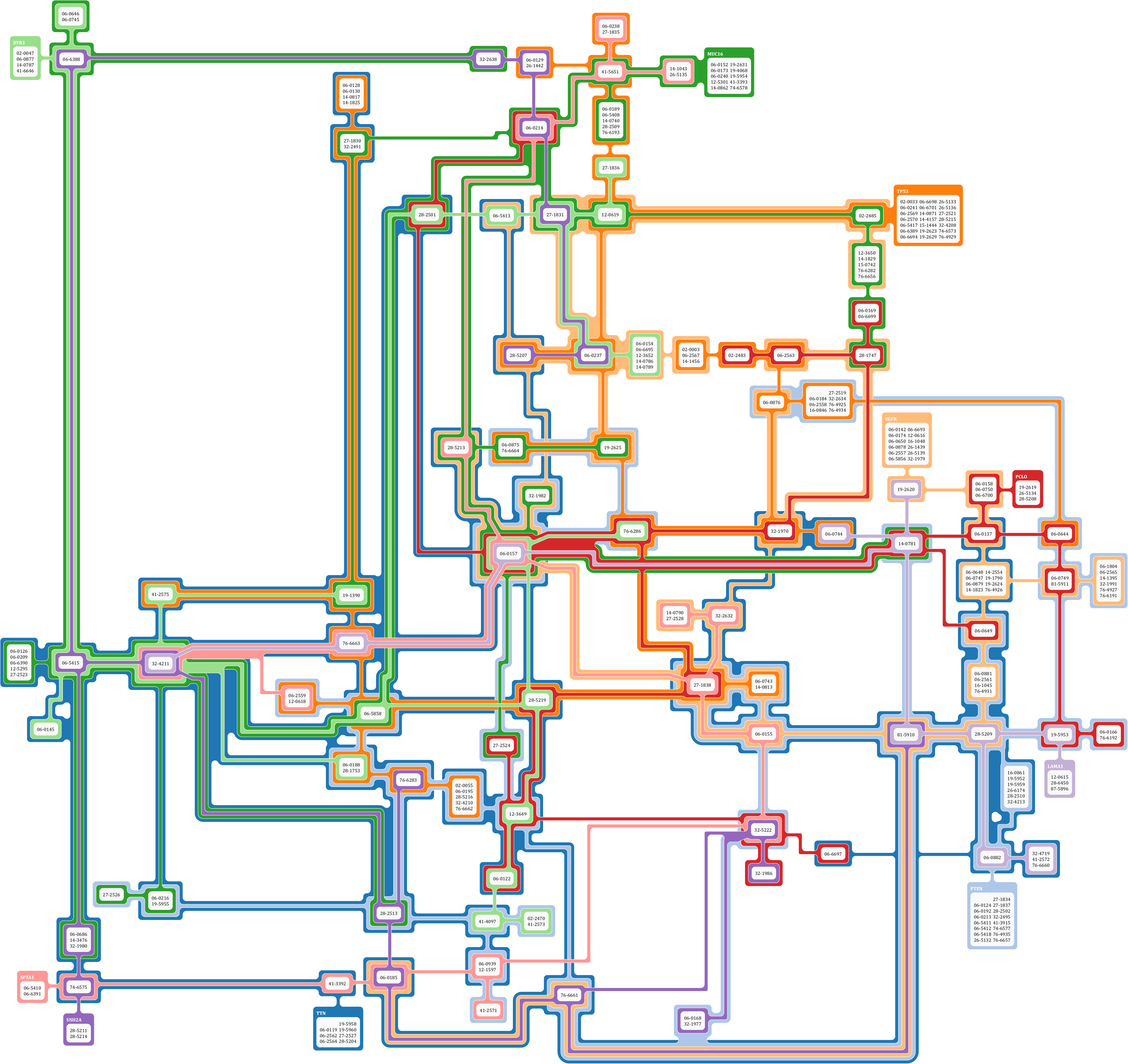}
        \caption{GraphSets.  Best of 1.000 runs, about 25 seconds.}
    \end{subfigure}
    \hfill
    \begin{subfigure}{0.48\textwidth}
        \includegraphics[width=\linewidth,height=\linewidth,keepaspectratio]{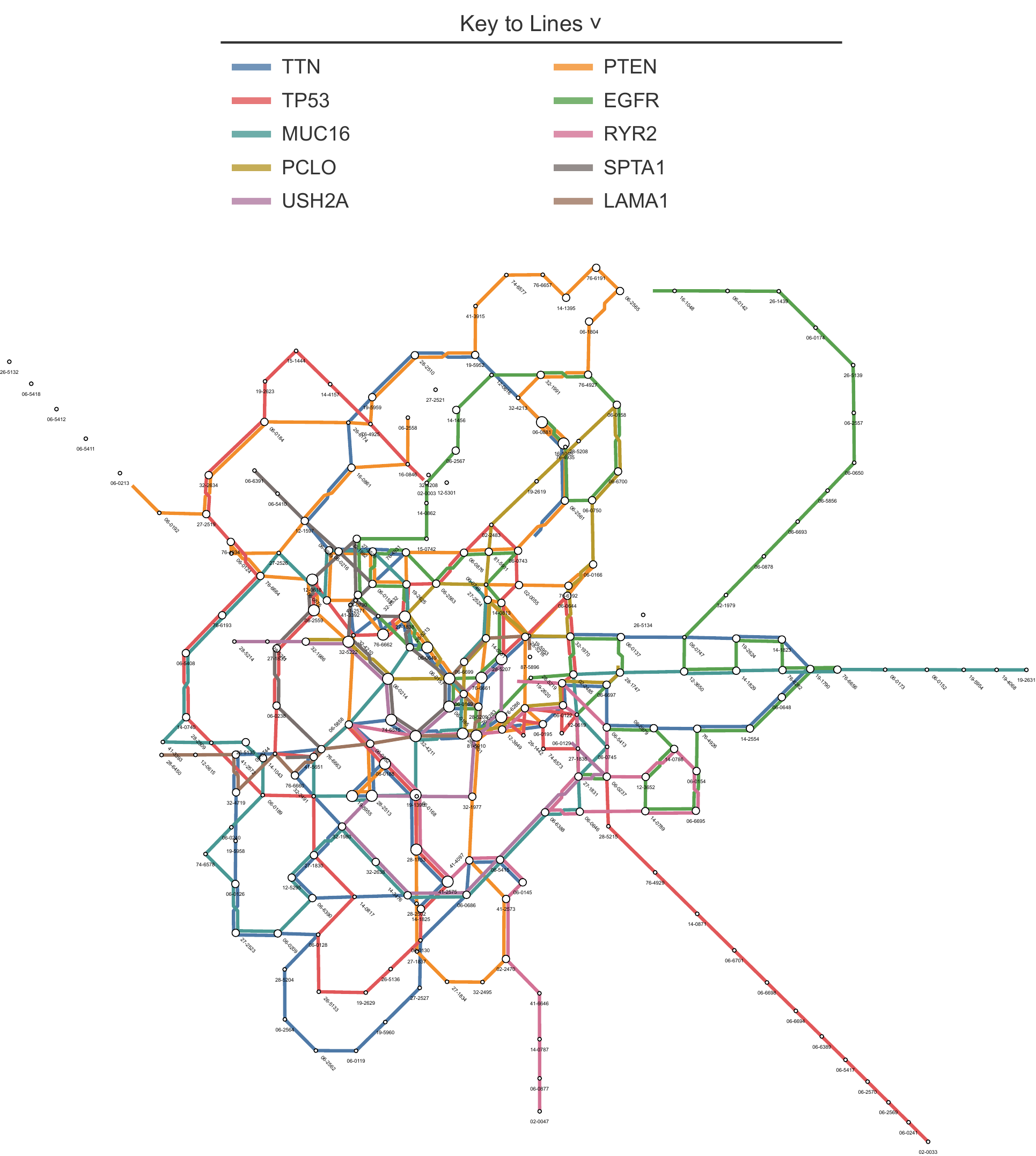}
        \caption{MetroSets.}
    \end{subfigure}
    \caption{``Mutations'' a subset of the dataset in UpSetR~\cite{conway2017upsetr}. Only GraphSets and MetroSets can visualize set systems of this size. We note that in MetroSets some lines do not render properly and quite a few are not straight.}
    \label{fig:moves_huge}
\end{figure*}

\begin{figure*}
    \centering
    \begin{subfigure}{0.48\textwidth}
        \includegraphics[width=\linewidth,height=\linewidth,keepaspectratio]{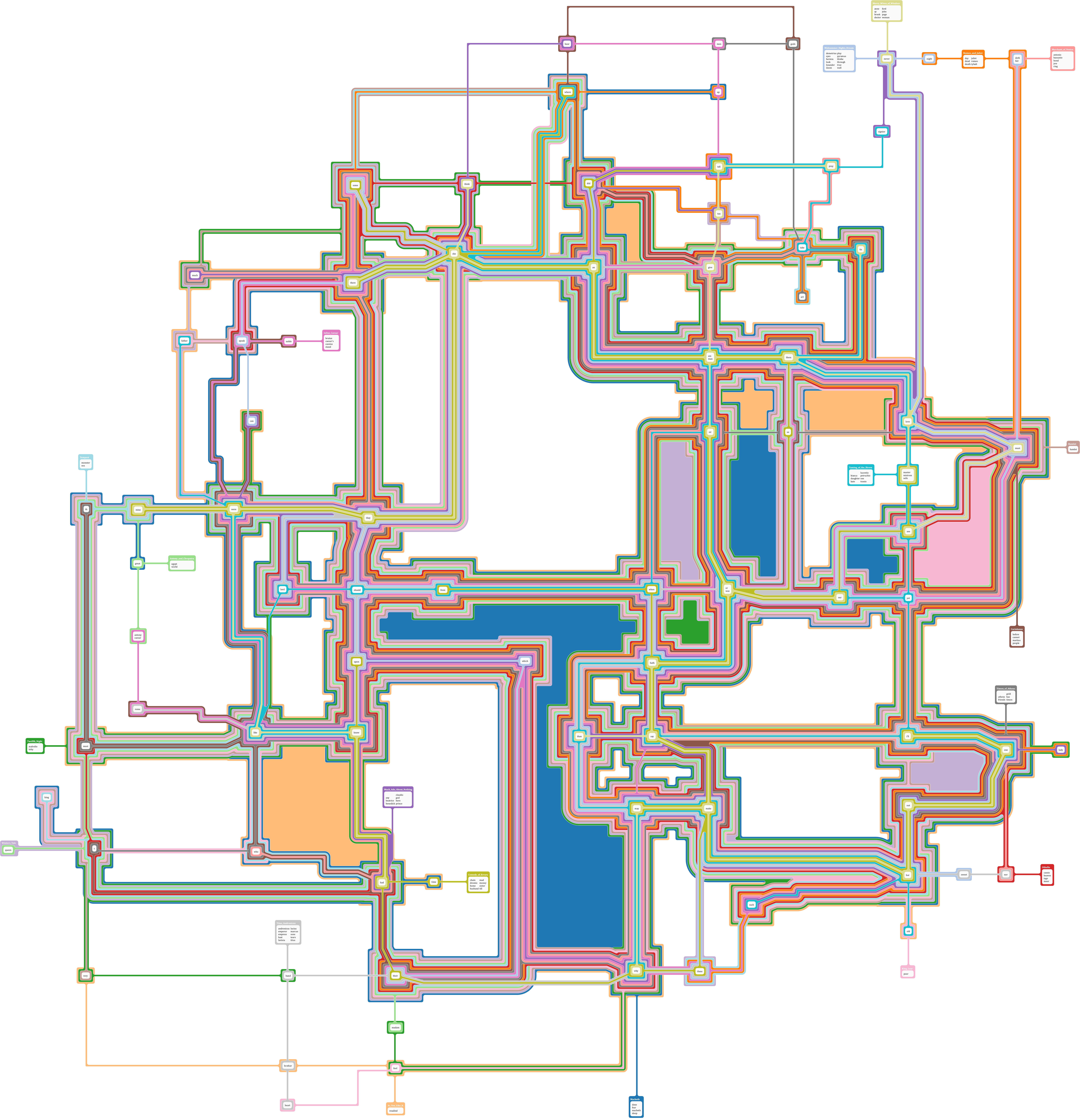}
        \caption{GraphSets.  Best of 1.000 runs.}
    \end{subfigure}
    \hfill
    \begin{subfigure}{0.48\textwidth}
        \includegraphics[width=\linewidth,height=\linewidth,keepaspectratio]{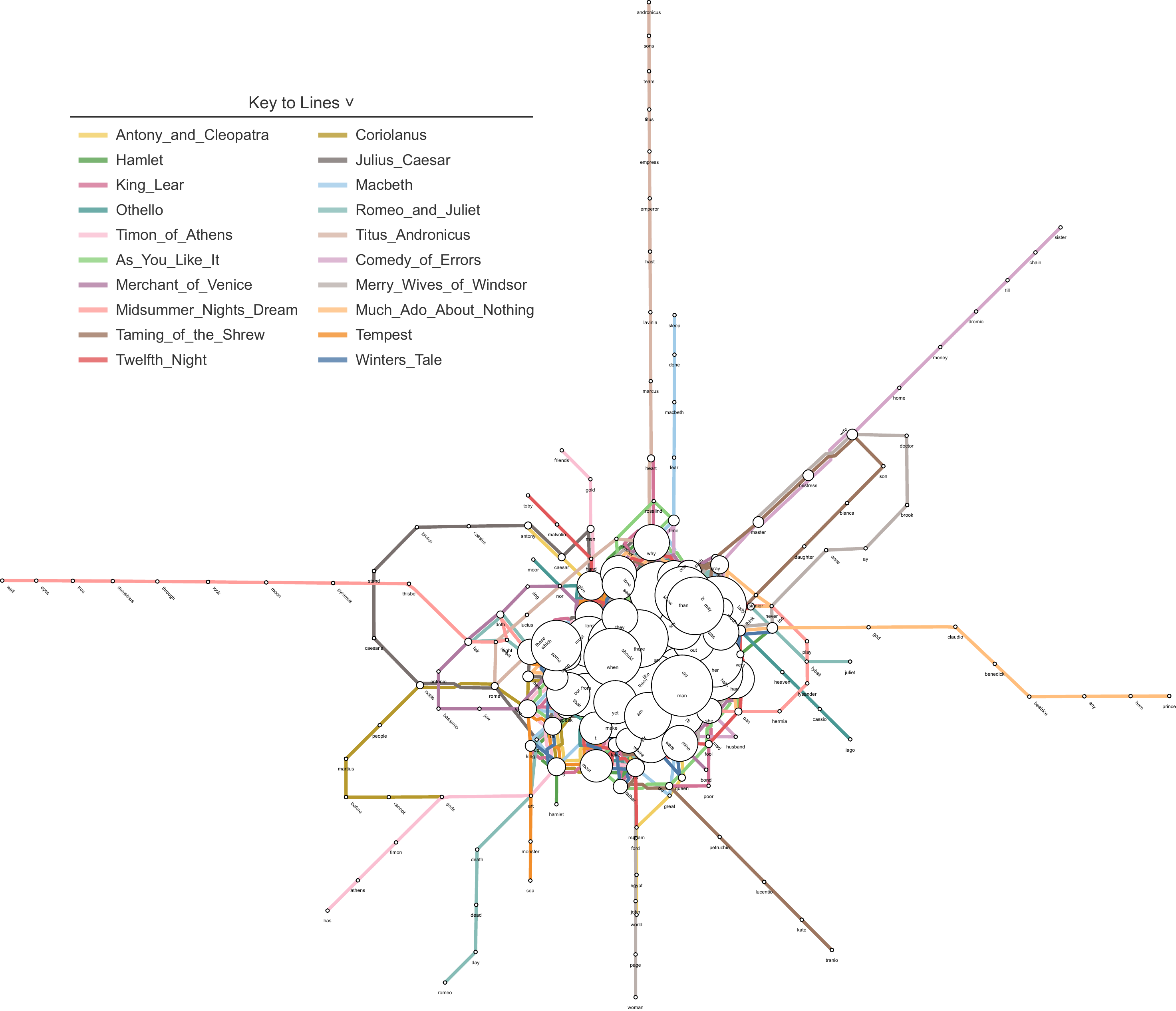}
        \caption{MetroSets. }
    \end{subfigure}
    \caption{``Shakespeare 20'' the most frequently words in 20 plays of Shakespeare, constructed by AI in the same manner as Shakespeare 10.}
    \label{fig:shakespeare_20}
\end{figure*}

\begin{figure*}
    \centering
    \includegraphics[width=\linewidth]{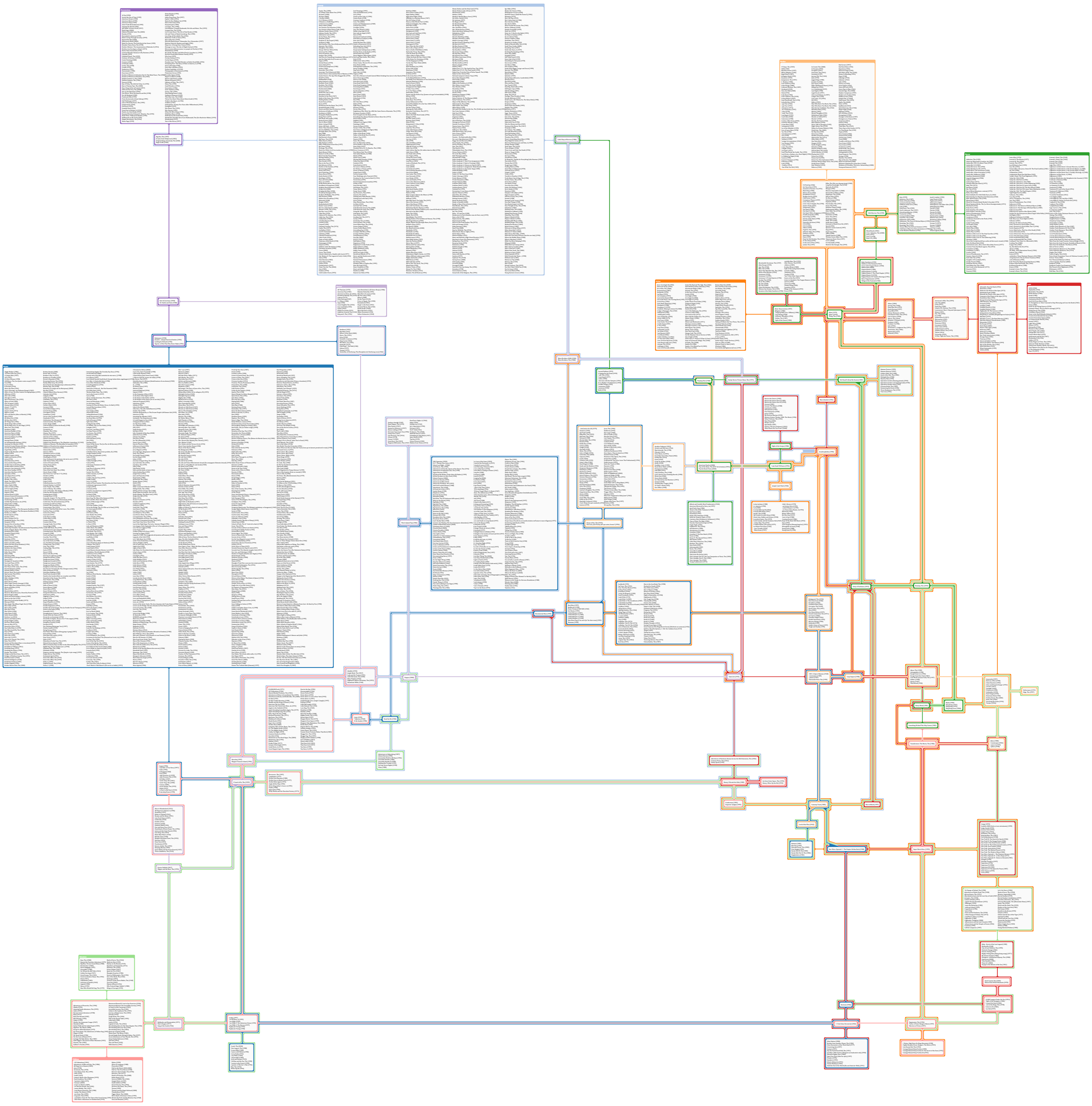}
    \caption{``Movies'' a subset of the dataset in UpSetR~\cite{conway2017upsetr}. Best of 1.000 runs, about 20 seconds. MetroSets website does not allow inputs of more than 500 elements.}
    \label{fig:movies}
\end{figure*}

On the large datasets in \autoref{fig:moves_huge} and \ref{fig:shakespeare_20}, only MetroSets is sufficiently fast (with code available) to allow for comparison. MetroSets struggles to deal with such complex datasets: rendering issues (e.g. disconnected lines) appear in \autoref{fig:moves_huge} and the elements with high depth cause excessive circle overlap in \autoref{fig:shakespeare_20}. Our method gives an uncluttered, adequately rendered layout, though it has considerable white space to keep links simple. We also observe that in various places, the support of a single hyperedge self-intersections. However, this does not cause issues with the rendering and remains readable. The larger gaps make filling faces possible less effective as it draws excessive attention (as illustrated in \autoref{fig:shakespeare_20}), and thus we disabled it in \autoref{fig:moves_huge} and \autoref{fig:movies}. Note that for \autoref{fig:shakespeare_20}, disabling it would amount to the same visualization, but without the large colored areas.

To test the limits, we also show a very large dataset in \autoref{fig:movies}. The set structure itself is actually not very complex, with comparatively few sets. But the number of elements is high, making zones that spell out each label take up considerable space. Yet, the use of zones makes it possible to compute such a layout efficiently, and still represent every label in a relatively compact manner. 

\section{Discussion and conclusion}\label{sec:discussion}

We presented GraphSets, an efficient and effective pipeline to compute abstract set visualizations. GraphSets uses standard building blocks from the graph drawing literature and uses existing implementations for its layout algorithms. The set visualizations created by GraphSets are competitive with the state-of-the-art on small to medium datasets. But unlike the state-of-the-art, GraphSets scales to several thousands of elements with running times that do not exceed seconds. MetroSets is the only current system that is competitive in terms of computation speed. However, we could not run experiments on its webpage for more than 500 nodes. Furthermore, our figures clearly show that the MetroSets layout is very space inefficient for larger datasets, which severely hampers readability. 

The ``Movies'' dataset might push beyond the usability boundary for set visualizations with enclosing shapes; however, thanks to GraphSets there are now set visualizations large enough to argue the point. It may also inspire future research designing interactions for such set systems. One could imagine that collapsing each zone by not drawing all labels could give a high-level structural overview. Interaction could allow, for example, to select parts of the overview for further analysis, expand zones with labels, to implement Shneiderman’s Visual Information-Seeking Mantra \cite{shneiderman1996eyes}. While our pipeline can likely support redrawing at (near)interactive speeds, it then warrants to specifically also study the stability of the resulting layouts, to support transitions between layouts and to maintain the mental map of the visualization.

In conclusion: GraphSets is a simple pipeline that delivers abstract set visualizations of high quality at interactive speeds for datasets of any reasonable size -- and beyond.

\mypar{AI Statement.}
We used AI for coding assistance, to infer the Shakespeare10 dataset from the figures in~\cite{riche2010untangling,alper2011design}, to create the Shakespeare20 dataset, to create the movies and mutation datasets as subsets of the datasets with the same name published with UpSetR~\cite{conway2017upsetr}, and for recoloring figures to match set colors between different set visualizations.

\clearpage

\printbibliography                

@article{conway2017upsetr,
  title   = {{UpSetR}: An {R} package for the visualization
             of intersecting sets and their properties},
  author  = {Conway, Jake R. and Lex, Alexander
             and Gehlenborg, Nils},
  journal = {Bioinformatics},
  volume  = {33},
  number  = {18},
  pages   = {2938--2940},
  year    = {2017},
  doi     = {10.1093/bioinformatics/btx364}
}

@article{du1988matroids,
  title   = {Matroids and Subset Interconnection Design},
  author  = {Du, Ding-Zhu and Miller, Zevi},
  journal = {SIAM Journal on Discrete Mathematics},
  volume  = {1},
  number  = {4},
  pages   = {416--424},
  year    = {1988},
  doi     = {10.1137/0401042}
}

@article{di2022six,
  title={Six methods for transforming layered hypergraphs to apply layered graph layout algorithms},
  author={Di Bartolomeo, Sara and Pister, Alexis and Buono, Paolo and Plaisant, Catherine and Dunne, Cody and Fekete, Jean-Daniel},
  journal={Computer Graphics Forum},
  volume={41},
  number={3},
  pages={259--270},
  year={2022},
  doi={10.1111/cgf.14538}
}

@article{meulemans2013kelpfusion,
  title = {Kelp{F}usion: A hybrid set visualization technique},
  author = {Meulemans, Wouter and Riche, Nathalie Henry and Speckmann, Bettina and Alper, Basak and Dwyer, Tim},
  journal = {IEEE Transactions on Visualization and Computer Graphics},
  volume = {19},
  number = {11},
  pages = {1846--1858},
  year = {2013},
  doi = {10.1109/TVCG.2013.76},
}

@article{castermans2019short,
  title = {Short plane supports for spatial hypergraphs},
  author = {Castermans, Thom and Van Garderen, Mereke and Meulemans, Wouter and N{\"o}llenburg, Martin and Yuan, Xiaoru},
  journal = {Journal of Graph Algorithms and Applications},
  volume = {23},
  number = {3},
  pages = {463--498},
  year = {2019},
  doi = {10.7155/jgaa.00499},
}

@article{broek2024simplesets,
  title = {Simple{S}ets: Capturing Categorical Point Patterns with Simple Shapes},
  author = {van den Broek, Steven and Meulemans, Wouter and Speckmann, Bettina},
  journal = {IEEE Transactions on Visualization and Computer Graphics},
  volume = {31},
  number = {1},
  pages = {262--271},
  year = {2025},
  doi = {10.1109/TVCG.2024.3456168},
}

@article{rottmann2022mosaicsets,
  title = {Mosaic{S}ets: Embedding set systems into grid graphs},
  author = {Rottmann, Peter and Wallinger, Markus and Bonerath, Annika and Gedicke, Sven and N{\"o}llenburg, Martin and Haunert, Jan-Henrik},
  journal = {IEEE Transactions on Visualization and Computer Graphics},
  volume = {29},
  number = {1},
  pages = {875--885},
  year = {2022},
  doi = {10.1109/TVCG.2022.3209485},
}

@article{collins2009bubble,
  title = {Bubble {S}ets: Revealing set relations with isocontours over existing visualizations},
  author = {Collins, Christopher and Penn, Gerald and Carpendale, Sheelagh},
  journal = {IEEE Transactions on Visualization and Computer Graphics},
  volume = {15},
  number = {6},
  pages = {1009--1016},
  year = {2009},
  doi = {10.1109/TVCG.2009.122},
}

@article{alper2011design,
  title = {Design study of {LineSets}, a novel set visualization technique},
  author = {Alper, Basak and Riche, Nathalie and Ramos, Gonzalo and Czerwinski, Mary},
  journal = {IEEE Transactions on Visualization and Computer Graphics},
  volume = {17},
  number = {12},
  pages = {2259--2267},
  year = {2011},
  doi = {10.1109/TVCG.2011.186},
}

@article{alsallakh2016state,
  title = {The state-of-the-art of set visualization},
  author = {Alsallakh, Bilal and Micallef, Luana and Aigner, Wolfgang and Hauser, Helwig and Miksch, Silvia and Rodgers, Peter},
  journal = {Computer Graphics Forum},
  volume = {35},
  number = {1},
  pages = {234--260},
  year = {2016},
  doi = {10.1111/cgf.12722},
}

@article{valdivia2019paohvis,
  title = {Analyzing dynamic hypergraphs with parallel aggregated ordered hypergraph visualization},
  author = {Valdivia, Paola and Buono, Paolo and Plaisant, Catherine and Dufournaud, Nicole and Fekete, Jean-Daniel},
  journal = {IEEE Transactions on Visualization and Computer Graphics},
  volume = {27},
  number = {1},
  pages = {1--13},
  year = {2021},
  doi = {10.1109/TVCG.2019.2933196},
}

@article{oliver2023hypergraph,
  title = {Scalable hypergraph visualization},
  author = {Oliver, Peter and Zhang, Eugene and Zhang, Yue},
  journal = {IEEE Transactions on Visualization and Computer Graphics},
  volume = {30},
  number = {1},
  pages = {595--605},
  year = {2024},
  doi = {10.1109/TVCG.2023.3326599},
}

@inproceedings{fischer2021hypergraphvissurvey,
  title = {Towards a survey on static and dynamic hypergraph visualizations},
  author = {Fischer, Maximilian T and Frings, Alexander and Keim, Daniel A and Seebacher, Daniel},
  booktitle = {Proceedings of the 2021 IEEE Visualization Conference (VIS)},
  pages = {81--85},
  year = {2021},
  doi = {10.1109/VIS49827.2021.9623305},
}

@article{wang2022f2bubbles,
  author = {Wang, Yunhai and Cheng, Da and Wang, Zhirui and Zhang, Jian and Zhou, Liang and He, Gaoqi and Deussen, Oliver},
  doi = {10.1109/TVCG.2021.3114761},
  journal = {IEEE Transactions on Visualization and Computer Graphics},
  number = {1},
  pages = {422--432},
  title = {{F2-Bubbles}: Faithful bubble set construction and flexible editing},
  volume = {28},
  year = {2022},
}

@article{sadana2014onset,
  author = {Sadana, Ramik and Major, Timothy and Dove, Alistair and Stasko, John},
  doi = {10.1109/TVCG.2014.2346249},
  journal = {IEEE Transactions on Visualization and Computer Graphics},
  number = {12},
  pages = {1993--2002},
  title = {{OnSet}: A visualization technique for large-scale binary set data},
  volume = {20},
  year = {2014},
}

@article{jacobsen2021metrosets,
  author = {Jacobsen, Ben and Wallinger, Markus and Kobourov, Stephen and N{\"o}llenburg, Martin},
  doi = {10.1109/TVCG.2020.3030475},
  journal = {IEEE Transactions on Visualization and Computer Graphics},
  number = {2},
  pages = {1257--1267},
  title = {Metro{S}ets: Visualizing sets as metro maps},
  volume = {27},
  year = {2021},
}

@article{riche2010untangling,
  author = {Riche, Nathalie Henry and Dwyer, Tim},
  doi = {10.1109/TVCG.2010.210},
  journal = {IEEE Transactions on Visualization and Computer Graphics},
  number = {6},
  pages = {1090--1099},
  title = {Untangling {E}uler diagrams},
  volume = {16},
  year = {2010},
}

@article{rodgers2015lineardiagrams,
  author = {Rodgers, Peter and Stapleton, Gem and Chapman, Peter},
  doi = {10.1145/2810012},
  journal = {ACM Transactions on Computer-Human Interaction},
  number = {6},
  pages = {1--39},
  title = {Visualizing sets with linear diagrams},
  volume = {22},
  year = {2015},
}

@article{paetzold2023recteuler,
  author = {Paetzold, Patrick and Kehlbeck, Rebecca and Strobelt, Hendrik and Xue, Yumeng and Storandt, Sabine and Deussen, Oliver},
  doi = {10.1111/cgf.14814},
  journal = {Computer Graphics Forum},
  number = {3},
  pages = {87--98},
  title = {Rect{E}uler: Visualizing intersecting sets using rectangles},
  volume = {42},
  year = {2023},
}

@article{micallef2014eulerape,
  author = {Micallef, Luana and Rodgers, Peter},
  doi = {10.1371/journal.pone.0101717},
  journal = {PloS one},
  number = {7},
  pages = {e101717},
  title = {{eulerAPE}: Drawing area-proportional 3-{V}enn diagrams using ellipses},
  volume = {9},
  year = {2014},
}

@article{novakova2025blocksets,
	author = {Broek, Steven van den and Novakova, Neda and Todorov, Veselin and Dwyer, Tim and Speckmann, Bettina},
	doi = {10.48550/arXiv.2512.18055},
	journal = {arXiv preprint},
	pages = {2512.18055},
	title = {Block{S}ets: A Structured Visualization for Sets with Large Elements},
	year = {2025}
}

@article{lex2014upset,
  author = {Lex, Alexander and Gehlenborg, Nils and Strobelt, Hendrik and Vuillemot, Romain and Pfister, Hanspeter},
  journal = {IEEE Transactions on Visualization and Computer Graphics},
  title = {Up{S}et: Visualization of Intersecting Sets},
  year = {2014},
  volume = {20},
  number = {12},
  pages = {1983--1992},
  doi = {10.1109/TVCG.2014.2346248},
}

@article{dinkla2012kelpdiagrams,
  author = {Kasper Dinkla and Marc J. van Kreveld and Bettina Speckmann and Michel A. Westenberg},
  title = {Kelp {D}iagrams: Point Set Membership Visualization},
  journal = {Computer Graphics Forum},
  volume = {31},
  number = {3pt1},
  pages = {875--884},
  year = {2012},
  doi = {10.1111/J.1467-8659.2012.03080.X},
}

@inbook{ogdf,
author = {Chimani, M. and Gutwenger, C. and Jünger,  M. and Klau, G. W.  and Klein, K. and Mutzel, P.},
title = {The Open Graph Drawing Framework (OGDF)},
booktitle = {Handbook of Graph Drawing and Visualization},
editor={R. Tamassia},
year={2014},
publisher={CRC Press},
chapter={17}
}

@article{kamada1989algorithm,
  title={An algorithm for drawing general undirected graphs},
  author={Kamada, Tomihisa and Kawai, Satoru},
  journal={Information processing letters},
  volume={31},
  number={1},
  pages={7--15},
  year={1989},
  doi={10.1016/0020-0190(89)90102-6}
}

@article{zykov1974hypergraphs,
  title={Hypergraphs},
  author={Zykov, Alexander Aleksandrovich},
  journal={Russian Mathematical Surveys},
  volume={29},
  number={6},
  pages={89--156},
  year={1974},
  doi={10.1070/RM1974v029n06ABEH001303}
}

@inproceedings{bertault2000drawing,
  title={Drawing hypergraphs in the subset standard (short demo paper)},
  author={Bertault, Fran{\c{c}}ois and Eades, Peter},
  booktitle={International Symposium on Graph Drawing},
  pages={164--169},
  year={2000},
  organization={Springer},
  doi={10.1007/3-540-44541-2_15}
}

@article{makinen1990draw,
  title={How to draw a hypergraph},
  author={M{\"a}kinen, Erkki},
  journal={International Journal of Computer Mathematics},
  volume={34},
  number={3-4},
  pages={177--185},
  year={1990},
  publisher={Taylor \& Francis},
  doi={10.1080/00207169008803875}
}

@inproceedings{DBLP:conf/gd/KaufmannKS08,
  author       = {Michael Kaufmann and
                  Marc J. van Kreveld and
                  Bettina Speckmann},
  title        = {Subdivision Drawings of Hypergraphs},
  booktitle    = {Graph Drawing (GD'08)},
  series       = {Lecture Notes in Computer Science},
  volume       = {5417},
  pages        = {396--407},
  publisher    = {Springer},
  year         = {2008},
  doi          = {10.1007/978-3-642-00219-9_39},
}

@inproceedings{DBLP:conf/gd/GoethemKKMSW17,
  author       = {Arthur van Goethem and
                  Irina Kostitsyna and
                  Marc J. van Kreveld and
                  Wouter Meulemans and
                  Max Sondag and
                  Jules Wulms},
  title        = {The Painter's Problem: Covering a Grid with Colored Connected Polygons},
  booktitle    = {Proc.\ Graph Drawing and Network Visualization ({GD}'17)},
  series       = {Lecture Notes in Computer Science},
  volume       = {10692},
  pages        = {492--505},
  publisher    = {Springer},
  year         = {2017},
  doi          = {10.1007/978-3-319-73915-1_38},
  bibsource    = {dblp computer science bibliography, https://dblp.org}
}

@article{johnson1987hypergraph,
  title={Hypergraph planarity and the complexity of drawing Venn diagrams},
  author={Johnson, David S and Pollak, Henry O},
  journal={Journal of graph theory},
  volume={11},
  number={3},
  pages={309--325},
  year={1987},
  publisher={Wiley Online Library},
  doi={10.1002/jgt.3190110306}
}

@article{buchin2011planar,
  title={On planar supports for hypergraphs},
  author={Buchin, Kevin and van Kreveld, Marc and Meijer, Henk and Speckmann, Bettina and Verbeek, Kevin},
  journal={Journal of Graph Algorithms and Applications},
  volume={15},
  number={4},
  pages={533--549},
  year={2011},
  doi={10.7155/jgaa.00237}
}

@article{treemin,
title = {The clustering matroid and the optimal clustering tree},
author = {Korach, E. and Stern, M.},
journal = {Mathematical Programming},
volume = {98},
number = {1--3},
pages = {385--414},
year = {2003},
doi = {10.1007/s10107-003-0410-x}
}

@inproceedings{kmn-mtshled-14,
	Author = {Klemz, B. and Mchedlidze, T. and Nöllenburg, M.},
	Booktitle = {Algorithm Theory (SWAT'14)},
	Pages = {253--264},
	Series = {LNCS},
	publisher = {Springer},
	volume = {8503},
	Title = {Minimum Tree Supports for Hypergraphs and Low-Concurrency {E}uler Diagrams},
	Year = {2014},
	doi = {10.1007/978-3-319-08404-6_23}
}

@article{supportfirst,
	Author = {Johnson, David S. and Pollak, H. O.},
	Journal = {Journal of Graph Theory},
	Number = {3},
	Pages = {309--325},
	Title = {Hypergraph Planarity and the Complexity of Drawing {V}enn Diagrams},
	Volume = {11},
	Year = {1987},
	doi = {10.1002/jgt.3190110306}}

@article{coloredspanninggraphs,
 title     = {Colored Spanning Graphs for Set Visualization},
 author    = {F. Hurtado and M. Korman and M. van Kreveld and M. L\"offler and V. Sacrist\'an and A. Shioura and R. I. Silveira and B. Speckmann and T. Tokuyama},
 journal   = {Computational Geometry: Theory and Applications},
 year      = {2018},
 pages     = {262--276},
 volume    = {68},
 doi = {10.1016/j.comgeo.2017.06.006}
}

@article{planarsupports,
 title     = {On Planar Supports for Hypergraphs},
 author    = {K. Buchin and M. van Kreveld and H. Meijer and B. Speckmann and K. Verbeek},
 journal   = {Journal of Graph Algorithms and Applications},
 year      = {2011},
 pages     = {533--549},
 volume    = {15},
 number    = {4},
 doi = {10.7155/jgaa.00237}
}

@article{dobler2026representing,
  title={Representing hypergraphs by point-line incidences},
  author={Dobler, Alexander and Kobourov, Stephen and Mondal, Debajyoti and N{\"o}llenburg, Martin},
  journal={Discrete Mathematics \& Theoretical Computer Science},
  volume={28},
  year={2026},
  publisher={Episciences. org},
  doi={10.46298/dmtcs.15876}
}

@inproceedings{multicolor,
 title     = {Multi-colored spanning graphs},
 author    = {H. A. Akitaya and M. L\"offler and C. D. T\'oth},
 booktitle = {Graph Drawing and Network Visualization (GD'16)},
 year      = {2016},
 pages     = {81--93},
 series    = {LNCS},
 publisher = {Springer},
 volume = {9801},
 doi = {10.1007/978-3-319-50106-2_7},
}

@article{redbluetrees,
 title     = {On the Red/Blue Spanning Tree Problem},
 author    = {S. Bereg and M. Jiang and B. Yang and B. Zhu},
 journal   = {Theoretical Computer Science},
 year      = {2011},
 pages     = {2459--2467},
 volume    = {412},
 number    = {23},
 doi = {10.1016/j.tcs.2010.10.038}
}

@article{brandes,
	Author = {Brandes, Ulrik and Cornelsen, Sabine and Pampel, Barbara and Sallaberry, Arnaud},
	Doi = {10.1016/j.jda.2011.12.009},
	Journal = {Journal of Discrete Algorithms},
	Pages = {248--261},
	Title = {Path-Based Supports for Hypergraphs},
	Volume = {14},
	Year = {2012}}

@inproceedings{shneiderman1996eyes,
  author    = {Shneiderman, Ben},
  title     = {The Eyes Have It: A Task by Data Type Taxonomy for Information Visualizations},
  booktitle = {Proc. 1996 IEEE Symposium on Visual Languages},
  year      = {1996},
  pages     = {336--343},
  doi       = {10.1109/VL.1996.545307}
}


\end{document}